\documentclass[runningheads]{llncs}

\usepackage[T1]{fontenc}
\usepackage{mathtools}
\usepackage{graphicx}
\usepackage{tikz}
\usepackage{amssymb,amsfonts}
\usepackage{bm}
\usepackage{booktabs}
\usepackage{multirow}
\usepackage{array}
\usepackage{tabularx}
\usepackage{xcolor}
\usepackage{enumitem}
\usepackage[caption=false]{subfig}
\usetikzlibrary{arrows.meta,positioning,shapes.geometric,calc}
\usepackage[section]{placeins}
\usepackage[hidelinks]{hyperref}
\newcommand{\E}{\mathbb{E}}
\newcommand{\R}{\mathbb{R}}
\newcommand{\Var}{\mathrm{Var}}
\newcommand{\Cov}{\mathrm{Cov}}

\newcommand{\Tr}{\mathrm{Tr}}
\newcommand{\Adv}{\mathrm{Adv}}
\newcommand{\SNR}{\mathrm{SNR}}
\newcommand{\GradSNR}{\mathrm{Grad\text{-}SNR}}
\newcommand{\Span}{\mathrm{span}}
\newcommand{\Smid}{S_{\mathrm{mid}}}
\newcommand{\Cpair}{C_{\mathrm{pair}}}
\newcommand{\Din}{\Delta_{\mathrm{in}}}
\newcommand{\DX}{\Delta X}
\newcommand{\indep}{\perp\!\!\!\perp}

\newcommand{\includepaperfig}[3]{%
  \IfFileExists{#1}{%
    \includegraphics[width=#2]{#1}%
  }{%
    \fbox{\parbox{0.92\linewidth}{\centering\vspace{1.1em}\small\textbf{Figure Asset Placeholder}\\
    \texttt{\detokenize{#1}}\\[0.3em]#3\vspace{1.1em}}}%
  }%
}

\title{Breaking the Training Wall\texorpdfstring{\\}{ }in Neural Cryptanalysis:\texorpdfstring{\\$L^2(Q)$}{ L2(Q)} Rao-Blackwell Privileged Bridging%
  \thanks{This work was supported by the National Cyber Security-National Science and Technology Major Project under Grant No. 2026ZD1500700.}}
\titlerunning{\texorpdfstring{$L^2(Q)$}{L2(Q)} Rao-Blackwell Privileged Bridging}
\author{Xin Chen\inst{1,2} \and Xiutao Feng\inst{2}}
\authorrunning{X. Chen and X. Feng}
\institute{School of Advanved Interdisciplinary Science, University of Chinese Academy of Sciences, Beijing, China \and State Key Laboratory of Mathematical Sciences, Academy of Mathematics and Systems Science, Chinese Academy of Sciences, Beijing, China}
\hypersetup{pdftitle={Breaking the Training Wall in Neural Cryptanalysis: L2(Q) Rao-Blackwell Privileged Bridging},
  pdfauthor={Xin Chen and Xiutao Feng}}

\begin{document}
\maketitle

\begin{abstract}
Neural differential distinguishers can implicitly aggregate complex differential hulls, yet consistently stall at round counts well below the information-theoretic limit. We show that this ceiling is primarily an \emph{optimization training wall}: in deep rounds, binary real-versus-random labels retain unit variance, submerging stochastic gradients beneath mini-batch noise, while black-box neural scores lack a native composition rule across cipher splits.

We introduce \emph{$L^2(Q)$ Rao-Blackwell Privileged Bridging}, a framework that exploits white-box intermediate states exclusively during offline training while remaining strictly black-box online. Over a balanced joint trajectory distribution $Q$, it establishes an exact, assumption-free $L^2(Q)$ advantage decomposition for any bijective iterated cipher. Under the standard independent round-key assumption, regressing onto the intermediate posterior is Bayes-equivalent to directly regressing onto binary labels while eliminating early-round label variance. In practice, regressing onto $d$-channel ZCA-whitened intermediate bridge features recovers the projected online posterior and amplifies parameter gradient signal-to-noise ratio by $\Omega(1/\sigma_1)$ (exceeding $10^2\times$ in deep rounds).

Under strict black-box testing (up to $2^{26}$ ciphertext pairs), our method extends single-key neural distinguishing by two full rounds with high statistical confidence ($>5\sigma$) where end-to-end training collapses to random guessing: advancing PRESENT-64 from 8 to 10 key-protected rounds  and GIFT-64-128 from 7 to 9 rounds (while cutting 8-round data complexity by $44.8\times$). On SPECK32/64, it removes manual curricula at 7--8 rounds. Across all three ciphers, it substantially outperforms classical differential and prior end-to-end baselines. Moreover, the framework is architecture-agnostic: used as a drop-in training wrapper, it unlocks unmodified \texttt{DBitNet} on 9 standard rounds of PRESENT-64 and 9-round GIFT-64-128 where end-to-end training fails.
\end{abstract}

\section{Introduction}
\label{sec:intro}

Since Gohr's seminal work on Speck32/64 at CRYPTO 2019~\cite{gohr2019improving}, deep neural distinguishers have become a central paradigm in symmetric-key cryptanalysis. Unlike classical differential cryptanalysis, which tracks individual high-probability trails, neural distinguishers approximate the Bayes-optimal posterior over ciphertext pairs by implicitly aggregating differential hulls and value-coupled correlations~\cite{benamira2021deeper,bao2022enhancing,bellini2023autond}.

Despite extensive architectural exploration, end-to-end (E2E) neural distinguishers suffer from an abrupt round ceiling where training accuracy collapses to random guessing ($50\%$). Crucially, this collapse often occurs well before the statistical distinguishing advantage becomes impractical to exploit. On 10-round PRESENT-64 under the standard post-whitened specification, for instance, a genuine distinguishing signal is already detectable within $2^{25}$ ciphertext pairs, far below the $2^{64}$ codebook of a 64-bit block cipher. We identify this bottleneck as an \textbf{optimization training wall}: when an online network $h_\theta(C, C')$ is trained end-to-end on binary labels $Z \in \{-1, +1\}$, early-round encryption noise keeps the target variance fixed at $\Var(Z) = 1$, causing the per-sample gradient signal-to-noise ratio ($\GradSNR$) to decay proportionally to the full-round advantage. Once $\GradSNR$ falls below the mini-batch sampling floor $O(1/\sqrt{B})$ (where $B$ denotes the batch size), stochastic gradient descent (SGD) stalls permanently near initialization.

At the same time, neural cryptanalysis lacks a native composition rule. Classical differential trails $\alpha \xrightarrow{r_1} \beta$ and $\beta \xrightarrow{r_2} \gamma$ concatenate naturally across a fixed intermediate difference $\beta$. A black-box neural distinguisher, by contrast, outputs a scalar density-ratio score rather than a state-to-state transition distribution, preventing two shorter distinguishers from being chained directly across a cipher split $E = E_2 \circ E_1$.

\subsection{Related Work}
\label{sec:related}

\paragraph{Differential-Neural Cryptanalysis.}
Gohr~\cite{gohr2019improving} demonstrated that residual convolutional networks trained on binary real-vs.-random ciphertext pairs under a random-key-per-pair model outperform classical differential tables on reduced-round Speck32/64. Benamira et al.~\cite{benamira2021deeper} showed that neural distinguishers implicitly approximate posterior probabilities over truncated differential hulls and multi-round value constraints, while Bao et al.~\cite{bao2022enhancing} and Chen et al.~\cite{chen2023nd} extended them via conditional neutral bits and multi-pair inputs. To eliminate manual cipher-specific tuning, Baksi et al.~\cite{baksi2021ml} and Bellini et al.~\cite{bellini2023autond} introduced automated evolutionary input-difference search and cipher-agnostic dilated-convolution backbones (\texttt{DBitNet}).

Despite these advances, single-pair end-to-end training encounters sharp round ceilings on lightweight SPN ciphers. On \textbf{PRESENT-64}~\cite{bogdanov2007present}, early neural distinguishers reached 6--7 rounds~\cite{jain2020present}. Under the same single-pair, random-key-per-pair setting, Bellini et al.~\cite{bellini2023autond} reported a nominal 9-round PRESENT distinguisher using thresholded classification accuracy ($\mathrm{ACC}=0.5092$). However, their round-function implementation executes 9 iterations of $\mathrm{ARK}(K_i) \to \mathrm{sBox} \to \mathrm{pLayer}$ without the final post-whitening key addition $K_{10}$, which is cryptanalytically equivalent to \textbf{8 full post-whitened SPN rounds} (Proposition~\ref{prop:whitening}). On \textbf{GIFT-64}~\cite{banik2017gift}, Sun et al.~\cite{sun2022gift} reported single-pair neural distinguishers up to 6 rounds, and Xu et al.~\cite{xu2025optimal} recently constructed the first differential-based neural distinguisher for \textbf{7-round} GIFT-64 via input-difference dataset evaluation (whereas Bellini et al.~\cite{bellini2023autond} did not evaluate GIFT-64). In our controlled evaluation with cipher-matched backbones, standard E2E training already exceeds $5\sigma$ at 9 standard rounds of PRESENT-64 ($Z = 6.53$) and 8 rounds of GIFT-64-128 ($Z = 22.39$), establishing strong internal baselines prior to E2E collapse at 10R PRESENT and 9R GIFT.

\paragraph{Curriculum Training, Trail Prepending, and Privileged Learning.}
Two strategies have previously been used to push beyond end-to-end round limits. First, classical differential trails can be prepended to a shorter neural distinguisher~\cite{gohr2019improving,bao2022enhancing}, but this forfeits the neural hull effect on $E_1$ and degrades whenever single-trail probabilities decay rapidly. Second, Gohr~\cite{gohr2019improving} employed manual multi-stage curriculum learning---pre-training on $R-1$ rounds with key-schedule or difference shifts to reach 8-round Speck32/64---which relies on fragile per-cipher heuristics and breaks when round-function representations change.

Our approach instead draws on \emph{Learning Using Privileged Information} (LUPI)~\cite{vapnik2009lupi} and classical Rao-Blackwellization~\cite{rao1945information,blackwell1947conditional}. Unlike generic knowledge distillation or heuristic auxiliary losses, our $L^2(Q)$ framework establishes an exact, assumption-free Hilbert-space advantage decomposition for any bijective iterated cipher (reducing to exact two-term orthogonal composition without key whitening under the independent round-key assumption). This guarantees that offline intermediate supervision targets the exact projected online posterior while eliminating early-round gradient variance.

\subsection{Our Approach: Offline White-Box Privilege, Online Black-Box Execution}
\label{sec:our_approach}

Our core insight exploits an inherent asymmetry in cryptanalysis: \emph{while intermediate cipher states $\Smid = (X, X')$ between $E_1$ and $E_2$ are strictly hidden from the adversary during online attacks, the cipher specification is completely white-box during offline training.}

\begin{figure}[t]
\centering
\includegraphics[width=0.98\textwidth]{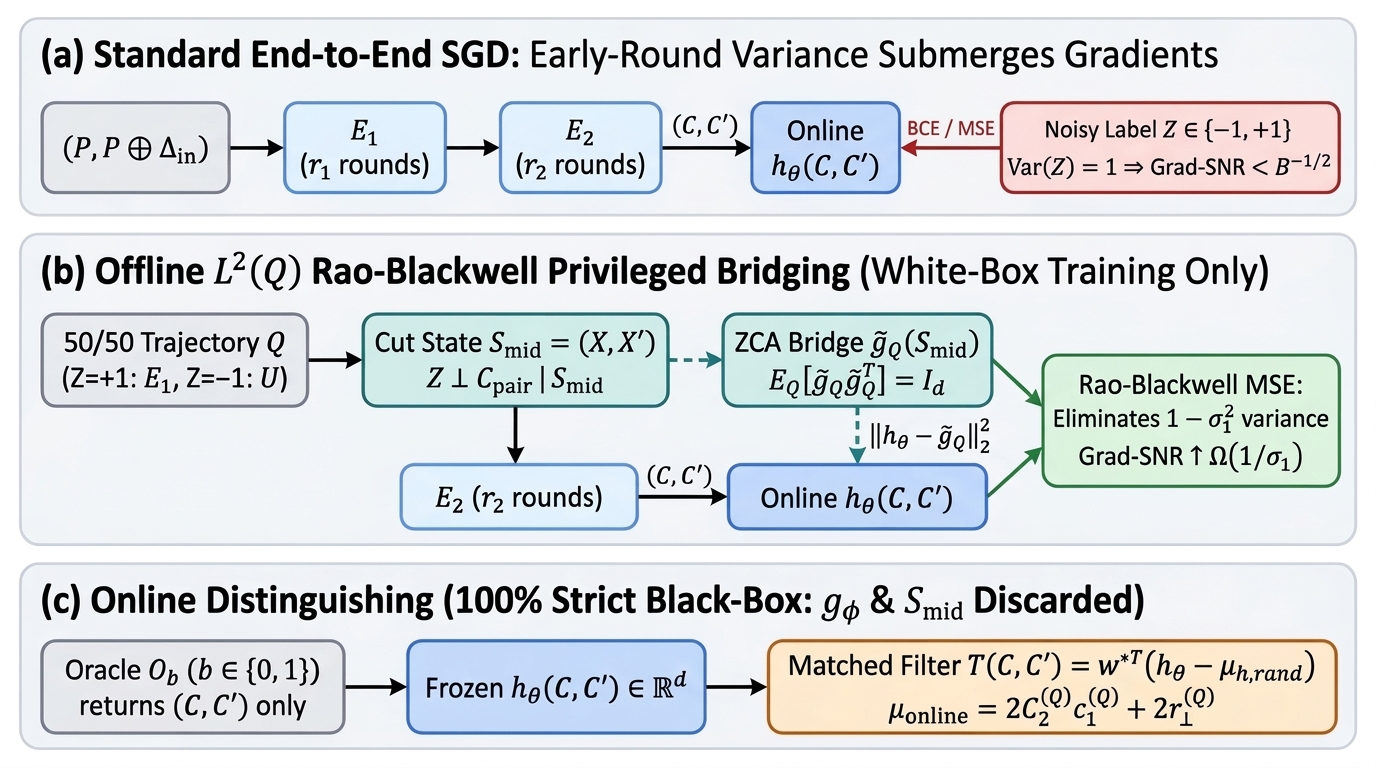}
\caption{Overview of $L^2(Q)$ Rao-Blackwell Privileged Bridging: (a) end-to-end SGD suffers gradient submergence due to unit label variance $\Var(Z)=1$; (b) offline white-box training regresses $\mathbf{h}_\theta$ onto ZCA-whitened intermediate features $\tilde{\mathbf{g}}_Q(\Smid)$, eliminating $E_1$ variance and targeting the projected posterior (recovering the exact Bayes score under cross-cut subkey independence when $\E_Q[g_\perp^*(\Smid)\mid\Cpair]=0$); (c) online execution discards $\mathbf{g}_\phi$ and $\Smid$, operating as a strictly black-box matched filter.}
\label{fig:overview}
\end{figure}

We formulate neural distinguisher composition in the Hilbert space $L^2(Q)$ induced by a balanced 50/50 trajectory distribution $Q$ (Figure~\ref{fig:overview}). During offline training, a white-box bridge network $\mathbf{g}_\phi(\Smid)$ extracts $d$ ZCA-whitened intermediate features $\tilde{\mathbf{g}}_Q(\Smid)$, and the online distinguisher $\mathbf{h}_\theta(C, C')$ is trained via mean squared error (MSE) to regress onto $\tilde{\mathbf{g}}_Q(\Smid)$ rather than the noisy binary label $Z$. For any bijective iterated cipher and any key schedule, this yields an exact three-term $L^2(Q)$ decomposition separating the bridged advantage, the subspace residual, and the cross-cut key-schedule defect $\bm{\delta}_{\mathrm{ks}}$. When cross-cut subkey independence holds, $\bm{\delta}_{\mathrm{ks}}$ vanishes and conditioning on $\Smid$ invokes the Rao-Blackwell theorem~\cite{rao1945information,blackwell1947conditional} to integrate out early-round variance across $E_1$: using the exact posterior $g^*(\Smid)$ preserves the exact Bayes-optimal online score, while in practice a finite-dimensional $d$-channel bridge $\tilde{\mathbf{g}}_Q(\Smid)$ recovers the projected posterior $\E_Q[\Pi_{\Span(1,\mathbf{g}_\phi)}(g^*)(\Smid) \mid \Cpair]$---coinciding with the full Bayes score whenever the projection residual vanishes given $\Cpair$---and amplifies parameter $\GradSNR$ by $\Omega(1/\sigma_1)$. Once offline training concludes, $\mathbf{g}_\phi$ and all intermediate states are discarded. Online distinguishing evaluates only $\mathbf{h}_\theta(C, C')$ with an offline-calibrated linear matched filter, preserving strict black-box validity.

\subsection{Main Contributions}
\label{sec:contributions}

\begin{itemize}[leftmargin=1.6em,itemsep=3pt]
  \item \textbf{Exact $L^2(Q)$ Privileged Bridging Theory (Section~\ref{sec:theory}):} Without assuming key-schedule independence or full-state whitening, we derive an exact three-term $L^2(Q)$ decomposition of the online distinguishing shift for any bijective iterated cipher under any key schedule (Theorem~\ref{thm:l2q}), isolating the bridged composition term, the bridge subspace residual, and the cross-cut key-schedule defect $\bm{\delta}_{\mathrm{ks}}$. As special cases under the independent round-key assumption (Corollary~\ref{cor:indep_keys}), cross-cut subkey independence yields conditional independence $Z \indep \Cpair \mid \Smid$ ($\bm{\delta}_{\mathrm{ks}} = \mathbf{0}$) without requiring key whitening, and further strengthens to $\DX$-conditioning under an independent, uniform full-width whitening key. We further establish formal Rao-Blackwell variance-reduction and $\Omega(1/\sigma_1)$ $\GradSNR$ amplification bounds (Lemma~\ref{lem:rb} and Theorem~\ref{thm:gradsnr}), and characterize partial-whitening shortcut traps and multi-hop recursive cascades (Propositions~\ref{prop:shortcut}--\ref{prop:dpi}).
  \item \textbf{Anti-Deadlock Bridging Pipeline and Leak-Free Protocol (Section~\ref{sec:method}):} We design a practical training and inference pipeline combining degree-1 differential anchoring with gated nonlinear residuals, differentiable in-batch ZCA whitening, and split-validation shrinkage matched filtering (\texttt{Val-Fit}/\allowbreak\texttt{Val-Pred}), supported by an unbiased U-statistic $\GradSNR$ diagnostic (Appendix~\ref{app:calibration}).
  \item \textbf{Deep-Round Random-Key-Per-Pair Distinguishing Across SPN and ARX Ciphers (Section~\ref{sec:experiments}):} Evaluating up to $N_{\mathrm{test}} = 2^{26}$ ciphertext pairs under the same-key-within-pair, independent-master-key-across-pairs model:
  \begin{itemize}[leftmargin=1.3em,itemsep=1.5pt]
    \item On \textbf{PRESENT-64} (standard post-whitened specification), we detect a $>5\sigma$ signal at \textbf{10 rounds} ($Z = 8.89$, $p = 3.0 \times 10^{-19}$, projected $Z{=}5$ pair budget $2^{24.34}$). This advances one full round beyond our matched-backbone E2E baseline ($Z = 6.53$ at 9R; $Z = 0.70$ at 10R) and two full post-whitened rounds beyond Bellini et al.'s 8-effective-round unwhitened 9R result~\cite{bellini2023autond} (Proposition~\ref{prop:whitening}).
    \item On \textbf{GIFT-64-128}, we detect a $>5\sigma$ signal at \textbf{9 rounds} ($Z = 7.90$, $p = 1.4 \times 10^{-15}$, projected pair budget $2^{24.68}$, $R^2 = 0.9727$), extending one full round beyond our matched-backbone E2E baseline ($Z = 22.39$ at 8R; $Z = 1.65$ at 9R) while reducing the 8-round projected pair budget by \textbf{44.8$\times$} ($Z = 149.87$, projected budget $2^{16.19}$ vs.\ E2E $2^{21.67}$).
    \item On \textbf{SPECK32/64}, we achieve curriculum-free 7--8 round convergence ($Z = 70.37$, projected pair budget $2^{14.37}$ at 8 rounds), approaching Gohr's staged 8R curriculum~\cite{gohr2019improving} without pre-training while matched-backbone E2E collapses ($Z = -0.05$). At 9 rounds, bridging unlocks $E_2$ optimization, though none of the tested 9R configurations crosses $Z \ge 5$ within $2^{26}$ pairs.
    \item \textbf{Classical Baselines, External E2E Architectures, and Plug-In Transfer (Section~\ref{sec:external_baselines}):} Across our evaluated baseline suite, our bridged distinguishers substantially outperform fixed-$\Din$ MILP single-trail proxies, three classical statistical baselines (\texttt{1-Bit DL}, \texttt{Trunc-Nibble}, \texttt{Linear LDA}), and external E2E neural baselines (\texttt{GohrResNet}, \texttt{DBitNet}) in deep rounds. Moreover, plugging our bridge objective into unmodified \texttt{DBitNet} achieves $Z = 62.56$ on 9R PRESENT, $Z = 40.46$ on 8R GIFT, and $Z = 6.15$ ($>5\sigma$) on 9R GIFT.
  \end{itemize}
\end{itemize}

\section{Preliminaries}
\label{sec:prelim}

\subsection{Iterated Block Ciphers and Structural Splits}

Let $E: \{0,1\}^n \times \mathcal{K} \to \{0,1\}^n$ be an $R$-round iterated block cipher on $n$-bit blocks whose key schedule produces round keys $K = (K_1, \dots, K_{R+1})$ (or $(K_1, \dots, K_R)$ without post-whitening). For any cut round $1 \le r_1 < R$ with $r_2 = R - r_1$, we decompose $E$ into two bijective sub-ciphers:
\begin{equation}
  E(P, K) = E_2\big(E_1(P, K^{(1)}),\, K^{(2)}\big),
\end{equation}
where $K^{(1)}$ and $K^{(2)}$ denote the subkeys entering the first $r_1$ and final $r_2$ rounds, respectively. A two-hop cascade $R = r_1 + r_2 + r_3$ analogously writes $E = E_3 \circ E_2 \circ E_1$. To evaluate generality across key-whitening and nonlinear structures, we study three representative primitives (bit-level specifications are given in Appendix~\ref{app:ciphers}):
\begin{itemize}[leftmargin=1.6em,itemsep=2pt]
  \item \textbf{PRESENT-64}~\cite{bogdanov2007present} (\emph{Full-Whitening SPN}, $n=64$, 80-bit key): Each round applies $\mathrm{ARK}(K_i) \to \mathrm{sBox} \to \mathrm{pLayer}$, followed by full 64-bit post-whitening with $K_{R+1}$.
  \item \textbf{GIFT-64-128}~\cite{banik2017gift} (\emph{Partial-Whitening SPN}, $n=64$, 128-bit key): Each round applies $\mathrm{SubCells} \to \mathrm{PermBits} \to \mathrm{ARK}$, XORing only 32 key bits into nibble positions $(b_0, b_1)$ while leaving $(b_2, b_3)$ unwhitened.
  \item \textbf{SPECK32/64}~\cite{beaulieu2013simon} (\emph{Unwhitened ARX}, $n=32$, 64-bit key): Each round updates two 16-bit words $(x, y)$ via $x \leftarrow (\mathrm{ROR}_{16}(x,7) \boxplus y) \oplus k_i$ and $y \leftarrow \mathrm{ROL}_{16}(y,2) \oplus x$.
\end{itemize}

\subsection{Distinguishing Threat Model, Statistical Test, and Pair Budgets}

\paragraph{Key Model (Random-Key-Per-Pair).}
We adopt the standard chosen-plaintext \emph{same-key-within-pair, independent-master-key-across-pairs} (random-key-per-pair) distinguishing model widely used in neural cryptanalysis~\cite{gohr2019improving,bellini2023autond}. For a fixed nonzero input difference $\Din \in \{0,1\}^n \setminus \{0\}$, an oracle $\mathcal{O}_b$ ($b \in \{0,1\}$) outputs independent ciphertext pairs $(C_i, C'_i)$: for $b = 1$ (real), a plaintext $P_i \sim U(\{0,1\}^n)$ and an independent master key $K_i \sim U(\mathcal{K})$ yield $(E(P_i, K_i), E(P_i \oplus \Din, K_i))$, so the two encryptions within each pair share $K_i$ while distinct pairs use independent master keys; for $b = 0$ (random), $(C_i, C'_i) \sim U(\{0,1\}^n) \times U(\{0,1\}^n)$. All reported statistical quantities ($\widehat{\SNR}$, Welch $Z$, projected $N_{\mathrm{req}}$, \texttt{ACC}, and \texttt{ROC-AUC}) characterize this \emph{random-key mixture distribution} over $K \sim U(\mathcal{K})$ rather than a fixed unknown key; extending claims to the fixed-key setting would require per-key evaluations and key-level success rates.

\paragraph{Distinguishing Test and Projected Pair Budget.}
Given a strictly black-box scalar score $T: \{0,1\}^{2n} \to \R$ (with no access to plaintexts, keys, or intermediate states), we define an empirical two-sample distinguishing test over an independent test stream of $N_{\mathrm{test}}$ real pairs from $\mathcal{O}_1$ and $N_{\mathrm{test}}$ random pairs from $\mathcal{O}_0$, with sample means $\bar{T}_{\mathrm{real}}, \bar{T}_{\mathrm{rand}}$ and sample variances $s_{\mathrm{real}}^2, s_{\mathrm{rand}}^2$. Because thresholded accuracy discards continuous likelihood information as per-pair accuracy approaches $50.0\%$ in deep rounds, we apply the one-sided Welch $Z$-test and reject $H_0$ whenever $Z \ge \tau$ at the preset discovery threshold $\tau = 5.0$ (asymptotic false-positive rate $\alpha = \Phi(-5) \approx 2.87 \times 10^{-7}$):
\begin{equation}
  Z = \frac{\bar{T}_{\mathrm{real}} - \bar{T}_{\mathrm{rand}}}{\sqrt{(s_{\mathrm{real}}^2 + s_{\mathrm{rand}}^2)/N_{\mathrm{test}}}}, \qquad
  \widehat{\SNR} = \frac{\bar{T}_{\mathrm{real}} - \bar{T}_{\mathrm{rand}}}{\sqrt{(s_{\mathrm{real}}^2 + s_{\mathrm{rand}}^2)/2}}, \qquad
  N_{\mathrm{req}} = \frac{50}{\widehat{\SNR}^2}.
  \label{eq:welch_metrics}
\end{equation}
Here $\widehat{\SNR} = Z\sqrt{2/N_{\mathrm{test}}}$ is the empirical standardized mean-shift effect size, with asymptotic standard error $\mathrm{SE}(\widehat{\SNR}) = \sqrt{2/N_{\mathrm{test}} + \widehat{\SNR}^2/(4N_{\mathrm{test}})}$ (reported as $95\%$ confidence intervals $\widehat{\SNR} \pm 1.96\,\mathrm{SE}$ in our tables). The quantity $N_{\mathrm{req}} = 50/\widehat{\SNR}^2$ represents the \emph{projected pair budget for expected two-sample $Z = 5$}, extrapolated from the observed mean shift and variance. Whenever an evaluated model fails to reach $Z \ge 5.0$ at $N_{\mathrm{test}}$, we mark its projected budget as \emph{below threshold} rather than extrapolating from near-zero noise.

\paragraph{Online Attack Complexity and Codebook Validity.}
Our reported metric $N_{\text{req}} = 50/\mathrm{SNR}^2$ provides a conservative upper bound on the actual one-sample online distinguishing budget against an unknown oracle $\mathcal{O}_b$. Specifically, because the null distribution $\mathcal{O}_0$ is public, the adversary can precompute $\mu_0 = \mathbb{E}_{\mathcal{O}_0}[T]$ and $\sigma_0^2 = \mathrm{Var}_{\mathcal{O}_0}(T)$ offline with zero oracle queries. In the deep weak-signal regime ($\sigma_{\text{real}}^2 \approx \sigma_0^2$), testing the sample mean $\bar{T}$ over $N_{\text{pairs}}$ queried ciphertext pairs ($2N_{\text{pairs}}$ chosen-plaintext queries) achieves false-positive rate $p_{\text{fp}}$ and detection power $1 - p_{\text{fn}}$ using $N_{\text{pairs}} \approx (z_{1-p_{\text{fp}}} + z_{1-p_{\text{fn}}})^2 / \mathrm{SNR}^2$, where $z_q$ denotes the $q$-quantile of $\mathcal{N}(0,1)$ . At the $5\sigma$ threshold ($z_{1-p_{\text{fp}}} = 5$, $p_{\text{fp}} \approx 2.87 \times 10^{-7}$), $N_{\text{req}} = 50/\mathrm{SNR}^2$ is $2\times$ the pair budget for $50\%$ power ($25/\mathrm{SNR}^2$, matching its total encryption query count) and still exceeds the $\approx 39.4/\mathrm{SNR}^2$ pairs required for $90\%$ power ($z_{0.9} \approx 1.28$). For single-key cryptographic validity under a fixed $\Delta_{\text{in}}$, $N_{\text{pairs}}$ must remain strictly below the $2^{n-1}$ codebook limit ($2^{63}$ for PRESENT/GIFT and $2^{31}$ for SPECK32).

\paragraph{Disjoint Test Protocol.}
All headline results are evaluated on a fresh test stream strictly disjoint from training and offline calibration streams (\texttt{Val-Fit}/\allowbreak\texttt{Val-Pred}); nested prefixes ($2^{22} \to 2^{26}$) of this stream are used solely to visualize $\sqrt{N}$-scaling consistency ($R^2(Z, \sqrt{N})$).

\subsection{Keyless Alignment and Effective Round Equivalence}

Applying any public, key-independent bijection to ciphertexts preserves the black-box threat model. In PRESENT-64 and GIFT-64, applying the inverse bit permutation ($P^{-1}$ or $P_{64}^{-1}$) commutes with final key XOR and groups each final S-box output into a contiguous nibble; in SPECK32, recovering $y_{R-1} = \mathrm{ROR}_{16}(x_R \oplus y_R, 2)$ is likewise keyless. Whenever enabled, keyless alignment is applied identically to all E2E baselines and bridged models.

Crucially, omitting final post-whitening in $\mathrm{ARK}$-first SPNs inflates nominal round counts by one full round:

\begin{proposition}[Post-Whitening Round Equivalence for ARK-First SPNs]
\label{prop:whitening}
Let $C_{\mathrm{no\text{-}white}}^{(R)} = (P \circ S)(X_{R-1} \oplus K_R)$ be the $R$-round output of PRESENT-64 without post-whitening key $K_{R+1}$, and let $C_{\mathrm{with\text{-}white}}^{(R-1)} = X_{R-1} \oplus K_R$ be the standard $(R-1)$-round post-whitened output. Because $P \circ S$ is a public bijection, $C_{\mathrm{no\text{-}white}}^{(R)} = (P \circ S)(C_{\mathrm{with\text{-}white}}^{(R-1)})$, so the Bayes-optimal (and any polynomial-time) black-box distinguishing advantage on $R$-round unwhitened PRESENT is strictly identical to that on $(R-1)$-round standard post-whitened PRESENT.
\end{proposition}

\noindent The proof appears in Appendix~\ref{app:prop1}. Unlike PRESENT, GIFT-64 terminates every round with $\mathrm{AddRoundKey}$ ($\mathrm{SubCells} \to \mathrm{PermBits} \to \mathrm{ARK}$), so even partial 32-bit key addition prevents keyless inversion of its final S-box layer. All PRESENT-64 experiments in this work strictly follow the CHES 2007 post-whitened specification~\cite{bogdanov2007present}.

\section{\texorpdfstring{$L^2(Q)$}{L2(Q)} Rao-Blackwell Privileged Bridging Theory}
\label{sec:theory}

\subsection{The Balanced Joint Trajectory Distribution \texorpdfstring{$Q$}{Q}}

A naive approach to composing $E = E_2 \circ E_1$ is to probe $E_2$ with uniformly random intermediate differences $\delta \sim U(\{0,1\}^n)$ and operate in $L^2(U)$. In deep rounds, however, $L^2(U)$ bridging breaks down for three reasons: (i) \emph{support mismatch}, since uniform 64-bit differences have expected Hamming weight $32$ and assign less than $2^{-45}$ mass to the sparse differential hulls generated by $E_1$; (ii) \emph{exploding density ratios}, as $P_{E_1}(\delta)/2^{-n}$ can exceed $2^{40}$; and (iii) \emph{key-schedule mismatch} across the cut.

We resolve all three obstacles by defining a \textbf{balanced 50/50 joint trajectory distribution $Q$} over $(Z, \Smid, \Cpair) \in \{-1, +1\} \times \{0,1\}^{2n} \times \{0,1\}^{2n}$ with $\Pr_Q(Z=+1) = \Pr_Q(Z=-1) = 1/2$:
\begin{itemize}[leftmargin=1.6em,itemsep=2pt]
  \item \textbf{Positive trajectory ($Z = +1$):} Sample $P \sim U(\{0,1\}^n)$ and master key $K$ (inducing $(K^{(1)}, K^{(2)})$). Compute $\Smid = (X, X') = (E_1(P, K^{(1)}), E_1(P \oplus \Din, K^{(1)}))$ and $\Cpair = (E_2(X, K^{(2)}), E_2(X', K^{(2)}))$.
  \item \textbf{Negative trajectory ($Z = -1$):} Sample $\Smid = (Y, Y') \sim U(\{0,1\}^n) \times U(\{0,1\}^n)$ independently together with an independent subkey $K^{(2)}$, and set $\Cpair = (E_2(Y, K^{(2)}), E_2(Y', K^{(2)}))$.
\end{itemize}

Because $E_2(\cdot, k_2) \times E_2(\cdot, k_2)$ is a bijection on $\{0,1\}^{2n}$ for every fixed $k_2$, the marginal law of $\Cpair$ given $Z = -1$ is strictly $U(\{0,1\}^{2n}) = \mathcal{O}_0$, while $\Cpair \mid (Z = +1)$ matches $\mathcal{O}_1$ identically. Meanwhile, half of all cut states under $Q$ originate directly from $P_{E_1}$, concentrating model capacity on reachable differential hulls while bounding the intermediate posterior within $[-1, +1]$.

\subsection{Exact \texorpdfstring{$L^2(Q)$}{L2(Q)} Advantage Decomposition and Independent-Key Special Cases}

Because $\Cpair \mid (Z = +1) \sim \mathcal{O}_1$ and $\Cpair \mid (Z = -1) \sim \mathcal{O}_0$ hold under $Q$ for any bijective iterated cipher and any key schedule, the online black-box distinguishing shift admits an exact three-term $L^2(Q)$ decomposition without assuming independent round keys or key whitening:

\begin{theorem}[Exact $L^2(Q)$ Three-Term Advantage Decomposition]
\label{thm:l2q}
Let $E = E_2 \circ E_1$ be any bijective iterated cipher under an arbitrary (deterministic or randomized) key schedule, and let $g^*(s) \triangleq \E_Q[Z \mid \Smid = s] = \frac{P_{E_1}(s) - 2^{-2n}}{P_{E_1}(s) + 2^{-2n}} \in [-1, 1]$ denote the exact intermediate posterior under $Q$. For any online distinguisher $\mathbf{h}: \{0,1\}^{2n} \to \R^d$ and any bridge $\mathbf{g}_\phi: \{0,1\}^{2n} \to \R^d$ with $\Sigma_g = \Cov_Q(\mathbf{g}_\phi) \succ 0$, let $\tilde{\mathbf{g}}_Q(s) \triangleq \Sigma_g^{-1/2}(\mathbf{g}_\phi(s) - \bm{\mu}_g)$ be its ZCA-whitened form ($\E_Q[\tilde{\mathbf{g}}_Q]=\mathbf{0}$, $\E_Q[\tilde{\mathbf{g}}_Q\tilde{\mathbf{g}}_Q^\top]=I_d$), and define
\begin{equation}
\begin{aligned}
  \mathbf{c}_1^{(Q)} &\triangleq \E_Q\big[Z \cdot \tilde{\mathbf{g}}_Q(\Smid)\big] \in \R^d, \\
  \mathbf{C}_2^{(Q)} &\triangleq \E_Q\big[(\mathbf{h}(\Cpair) - \bm{\mu}_{h,Q})\,\tilde{\mathbf{g}}_Q(\Smid)^\top\big] \in \R^{d \times d}.
\end{aligned}
  \label{eq:c1_c2_def}
\end{equation}
Then the online black-box mean shift $\bm{\mu}_{\mathrm{online}} \triangleq \E[\mathbf{h}(\Cpair) \mid Z=+1] - \E[\mathbf{h}(\Cpair) \mid Z=-1] = 2\,\E_Q[Z \cdot \mathbf{h}(\Cpair)]$ decomposes exactly in $L^2(Q)$ as
\begin{equation}
  \bm{\mu}_{\mathrm{online}} = 2\,\mathbf{C}_2^{(Q)}\mathbf{c}_1^{(Q)} + 2\,\mathbf{r}_\perp^{(Q)} + \bm{\delta}_{\mathrm{ks}},
  \label{eq:orth_decomp}
\end{equation}
where $\mathbf{r}_\perp^{(Q)} \triangleq \E_Q[\mathbf{h}_\perp(\Smid, \Cpair)\,g_\perp^*(\Smid)]$ is the orthogonal residual inner product of $g_\perp^* = g^* - (\mathbf{c}_1^{(Q)})^\top\tilde{\mathbf{g}}_Q$ and $\mathbf{h}_\perp = (\mathbf{h}-\bm{\mu}_{h,Q}) - \mathbf{C}_2^{(Q)}\tilde{\mathbf{g}}_Q$ in $\Span(1, \mathbf{g}_\phi)^\perp$, and
\begin{equation}
  \bm{\delta}_{\mathrm{ks}} \triangleq 2\,\E_Q\!\left[\Cov_Q\big(Z,\, \mathbf{h}(\Cpair) \;\big|\; \Smid\big)\right]
  \label{eq:delta_ks_def}
\end{equation}
is the cross-cut key-schedule defect.
\end{theorem}

Theorem~\ref{thm:l2q} separates the exact online shift under any real key schedule into three interpretable components: the bridged composition term $2\,\mathbf{C}_2^{(Q)}\mathbf{c}_1^{(Q)}$, the finite-dimensional bridge approximation residual $2\,\mathbf{r}_\perp^{(Q)}$, and the key-schedule defect $\bm{\delta}_{\mathrm{ks}}$. Under the standard independent round-key assumption (more weakly, cross-cut subkey independence) and optional full-state whitening, $\bm{\delta}_{\mathrm{ks}}$ vanishes identically and Theorem~\ref{thm:l2q} simplifies to two clean special cases:

\begin{corollary}[Independent Round-Key and Full-Whitening Special Cases]
\label{cor:indep_keys}
Suppose $K^{(2)}$ under $Z = +1$ is independent of $(P, K^{(1)})$ and shares the same marginal law as $K^{(2)}$ under $Z = -1$ (as holds under the standard independent round-key assumption). Then for any bijective iterated cipher:
\begin{enumerate}[leftmargin=1.8em,itemsep=3pt]
  \item \emph{(Independent Round Keys Without Whitening)} $Z \indep \Cpair \mid \Smid$ holds across the entire state space $\{0,1\}^{2n}$ without requiring key whitening. Consequently $\bm{\delta}_{\mathrm{ks}} = \mathbf{0}$, and Theorem~\ref{thm:l2q} reduces to the exact two-term orthogonal decomposition
  \begin{equation}
    \bm{\mu}_{\mathrm{online}} = 2\,\E_Q\big[g^*(\Smid)\cdot\mathbf{h}(\Cpair)\big] = 2\,\mathbf{C}_2^{(Q)}\mathbf{c}_1^{(Q)} + 2\,\mathbf{r}_\perp^{(Q)}.
    \label{eq:adv_identity}
  \end{equation}
  \item \emph{(Independent Full-State Whitening)} If additionally $E_2(x, K^{(2)}) = \tilde{E}_2(x \oplus K_{\mathrm{mid}}, \tilde{K}^{(2)})$ where a uniform $n$-bit whitening key $K_{\mathrm{mid}} \sim U(\{0,1\}^n)$ is independent of $(Z, \Smid, \tilde{K}^{(2)})$ (as in independent-round-key PRESENT-64), this strengthens to $\Cpair \indep (Z, \Smid) \mid \DX$, and hence $Z \indep \Cpair \mid \DX$. The intermediate posterior then collapses from $\Smid = (X, X')$ to $\DX = X \oplus X'$, giving $\bm{\mu}_{\mathrm{online}} = 2\,\E_Q[g_\Delta^*(\DX)\cdot\mathbf{h}(\Cpair)]$ with $g_\Delta^*(\delta) = \frac{P_{E_1}^\Delta(\delta) - 2^{-n}}{P_{E_1}^\Delta(\delta) + 2^{-n}}$.
\end{enumerate}
\end{corollary}

Proofs of Theorem~\ref{thm:l2q} and Corollary~\ref{cor:indep_keys} appear in Appendix~\ref{app:thm1}. For a linear readout $\mathbf{w}^*$, the empirical prediction gap $\hat{\varepsilon}_{\mathrm{gap}} = \widehat{\Adv}_{\mathrm{online}} - \widehat{\Adv}_{\mathrm{pred}}$ (with $\widehat{\Adv}_{\mathrm{pred}} = 2\,\mathbf{w}^{*\top}\hat{\mathbf{C}}_2^{(Q)}\hat{\mathbf{c}}_1^{(Q)}$) aggregates the subspace residual $2\mathbf{w}^{*\top}\mathbf{r}_\perp^{(Q)}$, the key-schedule defect $\mathbf{w}^{*\top}\bm{\delta}_{\mathrm{ks}}$, and finite-\texttt{Val-Pred} estimation error $O(1/\sqrt{N_{\mathrm{val}}})$; we therefore report the combined relative gap $|\hat{\varepsilon}_{\mathrm{gap}}/\widehat{\Adv}|$ in our tables without attributing it solely to $\bm{\delta}_{\mathrm{ks}}$.

\subsection{Rao-Blackwell Variance Elimination and Gradient SNR Amplification}

While Theorem~\ref{thm:l2q} and Corollary~\ref{cor:indep_keys} characterize how two cipher halves compose algebraically under arbitrary and independent round-key schedules, the next two results explain why privileged supervision overcomes the optimization training wall. In doing so, we distinguish between the idealized exact posterior $g^*(\Smid)$ and a finite-dimensional $d$-channel bridge $\tilde{\mathbf{g}}_Q(\Smid)$.

\begin{lemma}[Rao-Blackwell Risk Decomposition and Optimization Equivalence]
\label{lem:rb}
Let $\sigma_1^2 \triangleq \operatorname{Var}_Q(g^*(S_{\mathrm{mid}})) = \chi^2(P_{E_1} \| Q_{S_{\mathrm{mid}}}) \in [0, 1]$ (with $\sigma_1^2 > 0$ whenever $P_{E_1} \neq U$). For any scalar online distinguisher $h : \{0,1\}^{2n} \to \mathbb{R}$, let $\mathcal{R}_{\mathrm{E2E}}(h) = \mathbb{E}_Q[(h(C_{\mathrm{pair}}) - Z)^2]$ and $\mathcal{R}_{\mathrm{RB}}(h) = \mathbb{E}_Q[(h(C_{\mathrm{pair}}) - g^*(S_{\mathrm{mid}}))^2]$ denote the end-to-end and exact-posterior Rao-Blackwell MSE risks, respectively. Then:
\begin{enumerate}
    \item \emph{(General Key Schedule)} For any bijective iterated cipher and any key schedule,
    \begin{equation}
        \mathcal{R}_{\mathrm{E2E}}(h) = \mathcal{R}_{\mathrm{RB}}(h) + (1 - \sigma_1^2) - \delta_{\mathrm{ks}}(h),
        \label{eq:rb_risk}
    \end{equation}
    where $\delta_{\mathrm{ks}}(h) = 2\,\mathbb{E}_Q[\operatorname{Cov}_Q(Z, h(C_{\mathrm{pair}}) \mid S_{\mathrm{mid}})]$.
    \item \emph{(Exact Optimization Equivalence under Independent Round Keys)} Under Corollary~\ref{cor:indep_keys}($Z \perp\!\!\!\perp C_{\mathrm{pair}} \mid S_{\mathrm{mid}}$), $\delta_{\mathrm{ks}}(h) = 0$ identically for all $h$, yielding the exact constant-shift identity
    \begin{equation}
        \mathcal{R}_{\mathrm{E2E}}(h) = \mathcal{R}_{\mathrm{RB}}(h) + (1 - \sigma_1^2), \qquad 1 - \sigma_1^2 = \mathbb{E}_Q[\operatorname{Var}_Q(Z \mid S_{\mathrm{mid}})].
    \end{equation}
\end{enumerate}
\end{lemma}

Because the offset $1 - \sigma_1^2$ is strictly independent of $h$, $\mathcal{R}_{\mathrm{E2E}}$ and $\mathcal{R}_{\mathrm{RB}}$ are equivalent up to an additive constant: they induce identical risk landscapes over any hypothesis class $\mathcal{H}$, share identical population gradients $\nabla_\theta \mathcal{R}_{\mathrm{E2E}}(h_\theta) = \nabla_\theta \mathcal{R}_{\mathrm{RB}}(h_\theta)$ for any differentiable parametric family $\{h_\theta\}$, and attain the same unique Bayes minimizer $h^*(C_{\mathrm{pair}}) = \mathbb{E}_Q[Z \mid C_{\mathrm{pair}}]$, while replacing $Z$ with $g^*(S_{\mathrm{mid}})$ eliminates the early-round conditional variance $1 - \sigma_1^2$.
    
In deep rounds where $\sigma_1 \ll 1$, nearly all of the variance of $Z$ originates from early-round encryption noise in $E_1$. In practice, the exact posterior $g^*(\Smid)$ is unknown and is replaced by a $d$-channel unit-variance whitened bridge $\tilde{\mathbf{g}}_Q(\Smid)$. Theorem~\ref{thm:gradsnr} characterizes the population minimizer of this surrogate objective and quantifies the resulting parameter $\GradSNR$ gain.

\begin{theorem}[Subspace Projection Optimality and Parameter Gradient SNR Amplification]
\label{thm:gradsnr}
Consider the $d$-channel Rao-Blackwell MSE objective $\mathcal{L}_{\mathrm{RB}}(\mathbf{h}) = \frac{1}{2d}\E_Q[\|\mathbf{h}(\Cpair) - \tilde{\mathbf{g}}_Q(\Smid)\|_2^2]$ over measurable predictors $\mathbf{h} : \{0,1\}^{2n} \to \R^d$.
\begin{enumerate}[leftmargin=1.8em,itemsep=3pt]
  \item \emph{(Subspace Projection Optimality)} For any key schedule, the unique $L^2(Q)$ minimizer $\mathbf{h}^*(\Cpair) = \E_Q[\tilde{\mathbf{g}}_Q(\Smid) \mid \Cpair]$ satisfies $\mathbf{C}_2^{(Q)} = \Cov_Q(\mathbf{h}^*) \succeq 0$ and
  \[
    (\mathbf{c}_1^{(Q)})^\top \mathbf{h}^*(\Cpair) = \E_Q\!\big[\Pi_{\Span(1, \mathbf{g}_\phi)}(g^*)(\Smid) \;\big|\; \Cpair\big].
  \]
  Under Corollary~\ref{cor:indep_keys}(1) ($Z \indep \Cpair \mid \Smid$), $(\mathbf{c}_1^{(Q)})^\top \mathbf{h}^*(\Cpair)$ coincides with the full Bayes-optimal online score $h^*(\Cpair) = \E_Q[Z \mid \Cpair]$ if and only if $\E_Q[g_\perp^*(\Smid) \mid \Cpair] = 0$ almost surely.
  \item \emph{(Gradient SNR Amplification)} Under Corollary~\ref{cor:indep_keys}(1), assume $\sigma_1 > 0$. Let $\Phi(\Cpair) \in \R^p$ be a feature map with $\E_Q[\|\Phi\|_2^2] > 0$, and consider a linear readout initialized at $\mathbf{0}$ with Step-0 gradients $\mathbf{v}_{\mathrm{E2E}} = -Z\,\Phi(\Cpair)$ and $\mathbf{v}_{\mathrm{RB}} = -(g^*/\sigma_1)\,\Phi(\Cpair)$ satisfying $\E_Q[\mathbf{v}_{\mathrm{E2E}}] \neq \mathbf{0}$. Then $\E_Q[\mathbf{v}_{\mathrm{RB}}] = \frac{1}{\sigma_1}\E_Q[\mathbf{v}_{\mathrm{E2E}}]$ and
  \begin{equation}
    \frac{\GradSNR(\mathbf{v}_{\mathrm{RB}})}{\GradSNR(\mathbf{v}_{\mathrm{E2E}})} = \frac{1}{\sigma_1}\sqrt{\frac{1 - \rho_{\mathrm{E2E}}^2}{\kappa - \rho_{\mathrm{E2E}}^2/\sigma_1^2}},
    \label{eq:gradsnr_ratio}
  \end{equation}
  where $\rho_{\mathrm{E2E}}^2 = \|\E_Q[\mathbf{v}_{\mathrm{E2E}}]\|_2^2 / \E_Q[\|\Phi\|_2^2]$ and $\kappa = \E_Q[(g^*/\sigma_1)^2\|\Phi\|_2^2]/\E_Q[\|\Phi\|_2^2]$. In particular, if $\|\Phi(\Cpair)\|_2^2 \le B_\Phi \E_Q[\|\Phi\|_2^2]$ almost surely for a constant $B_\Phi > 0$, then $\kappa \le B_\Phi$ and the ratio in~\eqref{eq:gradsnr_ratio} is at least $\frac{1}{\sigma_1}\sqrt{(1 - \rho_{\mathrm{E2E}}^2)/B_\Phi}$.
\end{enumerate}
\end{theorem}

\noindent Proofs of Lemma~\ref{lem:rb} and Theorem~\ref{thm:gradsnr} are given in Appendices~\ref{app:lem21}--\ref{app:thm22}. Several practical consequences follow from~\eqref{eq:gradsnr_ratio}. First, at zero initialization, binary cross-entropy exhibits the same Step-0 $\GradSNR$ as end-to-end MSE (Remark~\ref{rem:bce}), so the comparison applies directly to standard BCE training. Second, under multi-round diffusion in $E_2$, normalized features typically satisfy $\kappa \approx 1$ and $\rho_{\mathrm{E2E}}^2 \ll 1$, giving an $\Omega(1/\sigma_1)$ amplification in $\GradSNR$; equivalently, the mini-batch size needed to clear the SGD noise floor drops by a factor of $\Omega(1/\sigma_1^2)$. Finally, as detailed in Appendix~\ref{app:thm22}, extending this analysis to $d$ orthonormal channels on an aligned shared backbone yields a scaling of up to $\Theta(\sqrt{d_{\mathrm{eff}}}/\sigma_{1,\mathrm{pen}})$ across $d_{\mathrm{eff}} \le d$ penetrating channels.

\subsection{Structural Trade-Offs: Shortcut Traps and Multi-Hop Regimes}
\label{sec:traps_multihop}

A natural question is how to learn the privileged bridge $\mathbf{g}_\phi$ itself. Training $\mathbf{g}_\phi$ greedily on $E_1$ alone (\emph{$E_1$-anchored RB}, \textsf{RB-Anchored}) risks \textbf{feature mismatch} when high-degree $E_1$ features fail to penetrate a strongly diffusing $E_2$ tail ($r_2 \ge 3$). Conversely, joint bidirectional optimization maximizing $\log |c_1(g)| + \beta \log |c_2(g)|$ with tilt $\beta > 1$ introduces a structural trade-off on partially whitened ciphers:

\begin{proposition}[Unwhitened Shortcut Trap]
\label{prop:shortcut}
Let $\mathcal{J}_\beta(g) = \log |c_1(g)| + \beta \log |c_2(g)|$, whereas single-channel online $\SNR$ scales with $|c_1(g)\,c_2(g)|$ ($\beta = 1$). If a high-advantage hull mode $g_A$ and a weakly biased, low-diffusion shortcut mode $g_B$ satisfy $|c_1(g_A)c_2(g_A)| > |c_1(g_B)c_2(g_B)| > 0$ and $|c_2(g_B)| > |c_2(g_A)| > 0$, then $\mathcal{J}_\beta(g_B) > \mathcal{J}_\beta(g_A)$ whenever
\begin{equation}
  \beta > \beta_{\mathrm{crit}} \triangleq \frac{\log\big(|c_1(g_A)| / |c_1(g_B)|\big)}{\log\big(|c_2(g_B)| / |c_2(g_A)|\big)} > 1.
  \label{eq:beta_crit}
\end{equation}
\end{proposition}

Proposition~\ref{prop:shortcut} (proved with finite-batch floor analysis in Appendix~\ref{app:prop3}) predicts a clear architectural dichotomy. In full-whitening SPNs such as PRESENT-64, no unwhitened state shortcut exists across $E_2$, so bidirectional alignment (\textsf{RB-Bridge}) strictly outperforms $E_1$-anchored \textsf{RB-Anchored}. In partial-whitening SPNs such as GIFT-64, where 32 bits bypass $\mathrm{AddRoundKey}$, setting $\beta > 1$ draws $\mathbf{g}_\phi$ toward unwhitened shortcuts unless the bridge is anchored to $E_1$.

Finally, when $r_1$ itself approaches a training wall, bridging extends recursively to a multi-hop cascade $E = E_3 \circ E_2 \circ E_1$: Hop~1 learns a $d_1$-dimensional representation $\mathbf{h}^{(1)}(S_2)$ across $E_2 \circ E_1$, which Hop~2 projects to supervise $\mathbf{h}^{(2)}(\Cpair)$ across $E_3$.

\begin{proposition}[Multi-Hop DPI Compression Loss]
\label{prop:dpi}
In the unified 3-stage Markov chain $Z \to S_1 \to S_2 \to \Cpair$ under $Q$, projecting the second-cut posterior $g_2^*(S_2) = \E_Q[Z \mid S_2]$ onto Hop~1's affine subspace $\mathcal{H}_1 = \Span(1, \mathbf{h}^{(1)}(S_2))$ incurs an irreducible compression loss $\Delta_{\mathrm{DPI}} = \E_Q[(g_2^* - \Pi_{\mathcal{H}_1}(g_2^*))^2] \ge 0$, reducing target variance to $\Var_Q(\Pi_{\mathcal{H}_1}(g_2^*)) = \Var_Q(g_2^*) - \Delta_{\mathrm{DPI}}$.
\end{proposition}

Proposition~\ref{prop:dpi} (proved in Appendix~\ref{app:prop4}) partitions cipher depths into three operating regimes: \textbf{Regime~I (Shallow)}, where E2E converges directly; \textbf{Regime~II (Single-Hop Sweet Spot)}, where full $R$-round E2E stalls but $(R - r_{\mathrm{tail}})$-round $E_1$ remains directly learnable, making single-hop bridging optimal by avoiding $\Delta_{\mathrm{DPI}}$ (observed on 10R PRESENT \texttt{8+2}); and \textbf{Regime~III (Multi-Hop Relay)}, where single-hop $E_1$ stalls or collapses into shortcuts, necessitating recursive cascading (observed on 8R/9R GIFT-64 and 9R SPECK32).

\section{Bridging Architecture, Training, and Black-Box Inference}
\label{sec:method}

\subsection{Anti-Deadlock Bridge Design and Cipher-Matched Backbones}

Initializing $\mathbf{g}_\phi$ as an unconstrained deep network produces chaotic, high-degree targets at Step~0 whose correlation across $E_2$ vanishes; consequently, $\mathbf{h}_\theta$ collapses to zero ($\mathrm{MSE} \approx 1.0$) and co-optimization deadlocks. We prevent this failure mode with an \textbf{Anchored-Linear + Gated-Nonlinear Bridge}:
\begin{equation}
  \mathbf{g}_\phi(\Smid) = W_{\mathrm{bit}}\,\mathbf{x}_{\Delta} + \alpha_{\mathrm{nl}} \cdot \mathrm{Net}_{\mathrm{nl}}(\Smid),
  \label{eq:bridge_arch}
\end{equation}
where $\mathbf{x}_\Delta \in \{-1, +1\}^n$ encodes the intermediate difference $\DX$ (providing degree-1, $E_2$-penetrable anchors from Step~0) and $\alpha_{\mathrm{nl}}$ gates the nonlinear residual branch $\mathrm{Net}_{\mathrm{nl}}$. Switching $\mathrm{Net}_{\mathrm{nl}}$'s input between difference-only ($\DX$) and state-pair ($(X, X', \DX)$) isolates value-coupled carry or S-box effects. For online distinguishers $\mathbf{h}_\theta$---and identically for all matched \textsf{E2E} baselines---we employ a 5-block nibble-aligned residual network (\texttt{NibbleResNet}) for PRESENT-64 and GIFT-64, and a circular 16-bit word ResNet with cross-bit rotation mixing (\texttt{SpeckWordResNet1D}) for SPECK32/64 (hyperparameters are detailed in Appendix~\ref{app:ciphers}).

\subsection{Alternating Optimization with Differentiable ZCA Whitening}
\label{sec:zca_opt}

Soft covariance penalties fail to prevent multi-channel collapse in deep rounds. At every training step, we instead apply \textbf{exact differentiable in-batch ZCA whitening} in FP32 to $\mathbf{G} = \mathbf{g}_\phi(\Smid) \in \R^{B \times d}$ via symmetric eigendecomposition ($\hat{\Sigma}_g = \frac{1}{B}\mathbf{G}_c^\top\mathbf{G}_c + \eta I_d$, $\tilde{\mathbf{G}}_Q = \mathbf{G}_c\hat{\Sigma}_g^{-1/2}$, $\eta = 10^{-4}$), enforcing exact channel orthonormality. Optimization alternates within a single two-timescale update loop ($K_{\mathrm{inner}} = 2$):
\begin{enumerate}[leftmargin=1.8em,itemsep=2pt]
  \item \textbf{Inner Update ($\theta$, $\phi$ frozen):} Minimize the pure Rao-Blackwell MSE objective
  \[
    \mathcal{L}_\theta = \frac{1}{dB}\sum_{i=1}^B \big\|\mathbf{h}_\theta(C_{\mathrm{pair},i}) - \mathrm{stopgrad}(\tilde{\mathbf{G}}_{Q,i})\big\|_2^2.
  \]
  \item \textbf{Outer Update ($\phi$, $\theta$ frozen):} Standardize $\mathbf{h}_\theta$ to $\tilde{\mathbf{H}}_Q$, compute $\hat{c}_{1,j} = \frac{1}{B}\sum_i Z_i \tilde{G}_{Q,ij}$ and $\hat{c}_{2,j} = \frac{1}{B}\sum_i \tilde{H}_{Q,ij}\tilde{G}_{Q,ij}$, and minimize the smooth, cusp-free log-product loss
  \begin{equation}
\begin{aligned}
    \mathcal{L}_\phi &= -\frac{1}{d}\sum_{j=1}^d \Bigl[\frac{1}{2}\log(\hat{c}_{1,j}^2 + \varepsilon_1^2) \\
    &\qquad {}+ \beta \log\!\Big(\varepsilon_2 + \varepsilon_2\,\mathrm{softplus}(\hat{c}_{2,j}/\varepsilon_2)\Big)\Bigr] \\
    &\quad {}+ \lambda_{\mathrm{sparse}}\|W_{\mathrm{bit}}\|_1.
\end{aligned}
    \label{eq:loss_phi}
  \end{equation}
\end{enumerate}
For two-hop cascades ($r_1 + r_2 + r_3$), Hop~1 trains a wider $d_1 = 32$ representation $\mathbf{h}^{(1)}$ to reduce $\Delta_{\mathrm{DPI}}$. Hop~2 then initializes $\mathbf{g}^{(2)}(S_2) = A_{\phi_2}\mathbf{h}^{(1)}(S_2) + \alpha_{\mathrm{res}}\mathbf{g}_{\mathrm{res}}(S_2)$ to the top-$16$ ZCA directions of $\mathbf{h}^{(1)}$ ranked by $|c_1|$, holding $\mathbf{g}^{(2)}$ stationary during warm-up so that $\mathbf{h}^{(2)}$ locks onto $E_3$ prior to co-adaptation.

\subsection{Leak-Free Offline Calibration and Strictly Black-Box Online Scoring}

After training, $\mathbf{g}_\phi$ is frozen and calibrated offline across two disjoint FP64 streams (\texttt{Val-Fit} and \texttt{Val-Pred}) to eliminate winner's-curse inflation. On \texttt{Val-Fit}, we freeze deterministic point-wise ZCA parameters $(\bm{\mu}_g, W_{\mathrm{zca}})$ and compute a shrinkage-regularized matched-filter vector $\mathbf{w}^* \in \R^d$ normalized to unit null variance under $\mathcal{O}_0$. On \texttt{Val-Pred}, we independently evaluate the unbiased theoretical prediction $\widehat{\Adv}_{\mathrm{pred}} = 2\,\mathbf{w}^{*\top}\hat{\mathbf{C}}_2^{(Q)}\hat{\mathbf{c}}_1^{(Q)}$ together with optional leak-free monotonic Platt/$\tanh$ post-calibration for heavy-tailed shallow rounds (full calibration details appear in Appendix~\ref{app:calibration}).

During \textbf{online distinguishing}, $\mathbf{g}_\phi$ and all intermediate states are discarded. Given ciphertext pairs $(C, C')$ from $\mathcal{O}_b$, the distinguisher computes only the strictly black-box scalar statistic
\begin{equation}
  T(C, C') = \mathbf{w}^{*\top}\big(\mathbf{h}_\theta(C, C') - \bm{\mu}_{h,\mathrm{rand}}\big),
\end{equation}
accumulated in streaming FP64 via Chan's parallel variance formula~\cite{chan1979updating} up to $N_{\mathrm{test}} = 2^{26}$ pairs per class.

\section{Cryptanalytic Evaluation and Empirical Analysis}
\label{sec:experiments}

\subsection{Experimental Setup and Overview}

We evaluate our bridging framework on PRESENT-64, GIFT-64-128, and SPECK32/64 under the random-key-per-pair distinguishing model of Section~\ref{sec:prelim}. All online test statistics are computed on fresh ciphertext streams strictly disjoint from the training and offline calibration sets (Val-Fit and Val-Pred). Cipher implementation details, hyperparameters, reference test-vector checks, and 5-round independent-key $L^2(Q)$ identity checks ($<0.5\%$ relative error) are documented in Appendix~\ref{app:ciphers}.

To separate the effect of privileged supervision from backbone capacity, all matched-backbone configurations share the same online architecture, keyless alignment, input difference $\Din$, and total gradient budget (allocating $2\times$ outer steps to end-to-end training to match $K_{\mathrm{inner}}=2$). We compare standard end-to-end training with binary cross-entropy logits (\textsf{E2E}, selected by best validation $Z$), two-stage $E_1$-anchored bridging (\textsf{RB-Anchored}), bidirectional alternating bridging (\textsf{RB-Bridge}), and two-hop cascading (\textsf{RB-Cascade}), along with an independent-subkey diagnostic (\textsf{RB-Indep}). Section~\ref{sec:external_baselines} additionally benchmarks against fixed-$\Din$ MILP single-trail bounds, three classical statistical baselines, and two published end-to-end architectures (GohrResNet~\cite{gohr2019improving} and DBitNet~\cite{bellini2023autond}), including direct transfer of our $L^2(Q)$ objective to an unmodified DBitNet backbone.

\begin{table}[!htb]
\centering
\caption{Summary of black-box neural distinguisher round coverage ($N_{\mathrm{test}} \le 2^{26}$).}
\label{tab:sota_overview}
\footnotesize
\setlength{\tabcolsep}{5.5pt}
\resizebox{\linewidth}{!}{%
\begin{tabular}{@{}llcccrrc@{}}
\toprule
& & \multicolumn{2}{c}{Max $>5\sigma$ Rounds} & \multicolumn{4}{c}{Online Evaluation at Max Round} \\
\cmidrule(lr){3-4} \cmidrule(lr){5-8}
Cipher & Type (Whitening) & Prior & Ours & $N_{\mathrm{test}}$ & Ours $Z$ & \textsf{E2E} $Z$ & Proj.\ $N_{\mathrm{req}}$ \\
\midrule
PRESENT-64  & SPN (full)    & 8R$^\dagger$~\cite{bellini2023autond} & \textbf{10R}    & $2^{26}$ & \textbf{8.89}  & $0.70$  & $2^{24.34}$ \\
GIFT-64-128 & SPN (partial) & 7R~\cite{xu2025optimal}               & \textbf{9R}     & $2^{26}$ & \textbf{7.90}  & $1.65$  & $2^{24.68}$ \\
SPECK32/64  & ARX (none)    & 8R$^\ddagger$~\cite{gohr2019improving}& \textbf{8R}$^*$ & $2^{22}$ & \textbf{70.37} & $-0.05$ & $2^{14.37}$ \\
\bottomrule
\end{tabular}
}
\vspace{3pt}
\parbox{\textwidth}{\scriptsize \emph{Note:} Evaluated under the random-key-per-pair mixture distribution on independent test streams; $N_{\mathrm{req}}$ is the projected pair budget for expected two-sample $Z=5$. $^\dagger$Unwhitened 9R PRESENT in~\cite{bellini2023autond} equals 8 standard post-whitened rounds (Proposition~\ref{prop:whitening}). $^\ddagger$Requires manual staged curriculum in~\cite{gohr2019improving}. $^*$Trained from scratch without curriculum; 9R SPECK32 remains below $Z=5$ at $N_{\mathrm{test}}=2^{26}$.}
\end{table}

Table~\ref{tab:sota_overview} summarizes the highest round counts crossing $Z \ge 5$ within $N_{\mathrm{test}} \le 2^{26}$ pairs. On PRESENT-64 and GIFT-64-128, $L^2(Q)$ Rao-Blackwell bridging advances single-key distinguishability by one full round beyond our matched-backbone \textsf{E2E} baselines (reaching 10 standard post-whitened rounds and 9 rounds, respectively). On SPECK32/64, it converges from scratch at 8 rounds without staged pre-training.

\subsection{PRESENT-64 (7--10 Rounds)}

\begin{figure}[!htb]
  \centering
  \subfloat[7R--10R projected pair budget vs.\ effective rounds.]{%
    \label{fig:present_u1}%
    \begin{minipage}[t]{0.49\textwidth}
      \includepaperfig{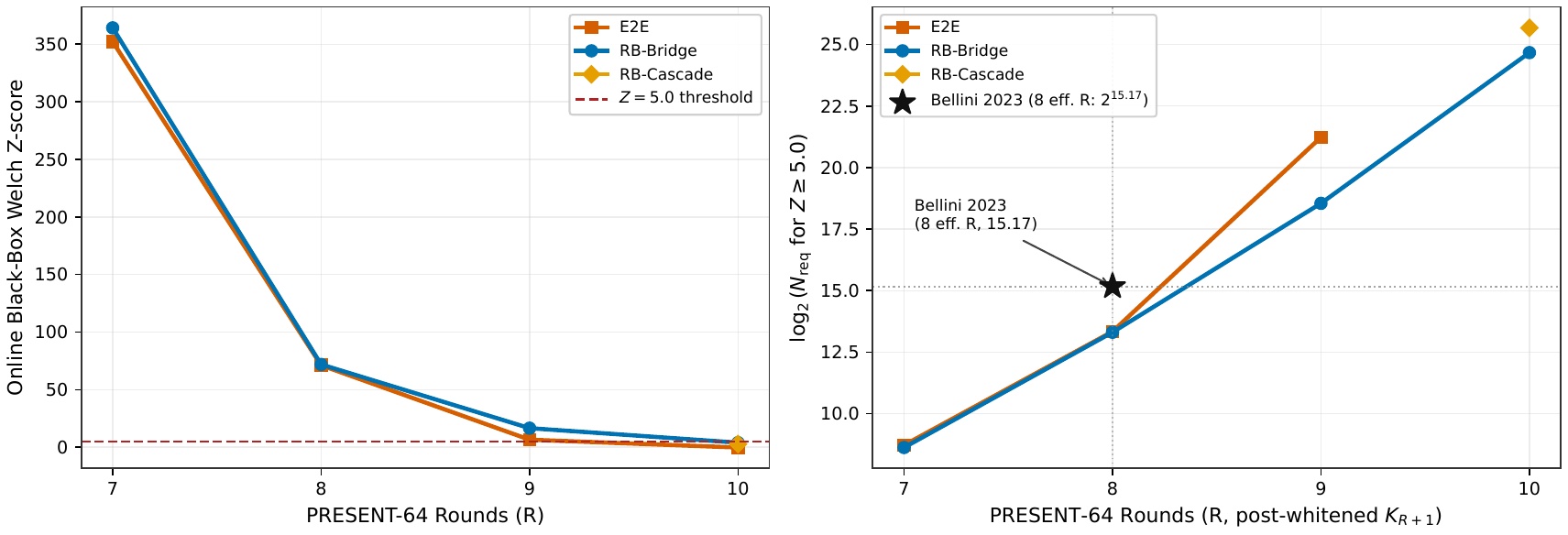}{\textwidth}{7R--10R PRESENT-64 round scaling (Bellini 2023 pinned at 8 effective rounds).}
    \end{minipage}%
  }\hfill
  \subfloat[10R nested-prefix $\sqrt{N}$ scaling ($2^{22}\to 2^{26}$).]{%
    \label{fig:present_u5}%
    \begin{minipage}[t]{0.49\textwidth}
      \includepaperfig{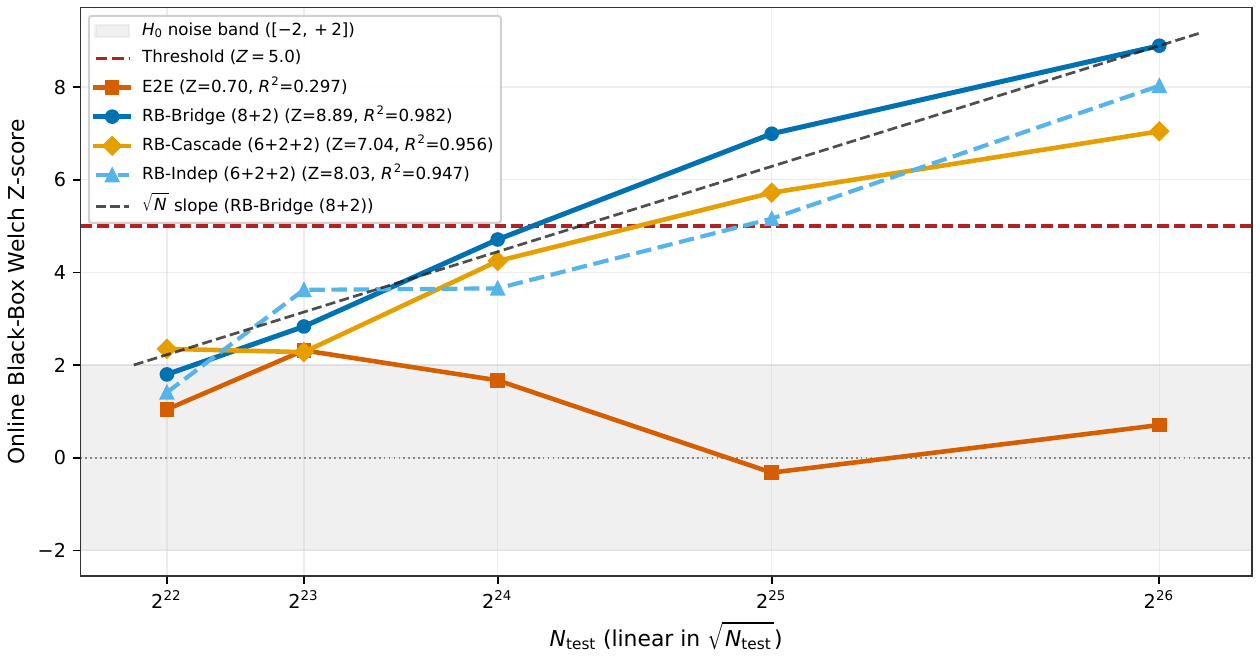}{\textwidth}{10R PRESENT-64 nested-prefix $\sqrt{N}$ scaling up to $N_{\mathrm{test}}=2^{26}$.}
    \end{minipage}%
  }
  \caption{PRESENT-64 round-scaling results and $N_{\mathrm{test}}=2^{26}$ independent-stream evaluation with nested-prefix $\sqrt{N}$ trend.}
  \label{fig:present_sota}
\end{figure}

Two-stage GPU screening over single- and structured two-nibble input differences selects $\Din^* = \texttt{0x000000D000000000}$ (nibble~9 set to \texttt{0xD}; Appendix~\ref{app:ciphers}). Table~\ref{tab:present_scaling} and Figure~\ref{fig:present_sota} report strict black-box results across 7 to 10 standard post-whitened rounds.

\begin{table}[!htb]
\centering
\caption{Black-box evaluation on PRESENT-64.}
\label{tab:present_scaling}
\resizebox{\textwidth}{!}{%
\begin{tabular}{@{}clccccc@{}}
\toprule
Rounds (Split) & Method & $N_{\mathrm{test}}$ & $\widehat{\SNR} \pm 95\%\text{ CI}$ & Welch $Z$ & $\log_2(N_{\mathrm{req}}\text{@}Z{=}5)$ & $|\hat{\varepsilon}_{\mathrm{gap}}/\widehat{\Adv}|$ \\
\midrule
7R (5+2) & \textsf{E2E}         & $2^{21}$ & $3.439 \pm 0.019 \times 10^{-1}$ & 352.15 & 8.72  & N/A   \\
7R (5+2) & \textsf{RB-Bridge}   & $2^{21}$ & $3.556 \pm 0.019 \times 10^{-1}$ & \textbf{364.18} & \textbf{8.63} & 0.064 \\
\midrule
8R (5+3) & \textsf{E2E}         & $2^{21}$ & $7.149 \pm 0.191 \times 10^{-2}$ & 73.21  & 13.26 & N/A   \\
8R (5+3) & \textsf{RB-Anchored} & $2^{21}$ & $7.170 \pm 0.191 \times 10^{-2}$ & 73.42  & 13.25 & 0.080 \\
8R (5+3) & \textsf{RB-Bridge}   & $2^{21}$ & $7.332 \pm 0.191 \times 10^{-2}$ & \textbf{75.08} & \textbf{13.18} & 0.042 \\
\midrule
9R (7+2) & \textsf{E2E}         & $2^{22}$ & $4.51 \pm 1.35 \times 10^{-3}$   & 6.53   & 21.23 & N/A   \\
9R (7+2) & \textsf{RB-Bridge}   & $2^{22}$ & $1.143 \pm 0.135 \times 10^{-2}$ & \textbf{16.55} & \textbf{18.55} & 0.131 \\
\addlinespace[2pt]
9R (6+3) & \textsf{E2E}         & $2^{22}$ & $1.39 \pm 1.35 \times 10^{-3}$   & 2.01   & below thr. & N/A \\
9R (6+3) & \textsf{RB-Anchored} & $2^{22}$ & $9.91 \pm 1.35 \times 10^{-3}$   & 14.34  & 18.96 & 0.070 \\
9R (6+3) & \textsf{RB-Bridge}   & $2^{22}$ & $1.117 \pm 0.135 \times 10^{-2}$ & \textbf{16.17} & \textbf{18.61} & 0.109 \\
\midrule
10R (10R)   & \textsf{E2E}        & $2^{26}$ & $1.22 \pm 3.38 \times 10^{-4}$ & 0.70          & below thr.     & N/A   \\
10R (8+2)   & \textsf{RB-Bridge}  & $2^{26}$ & $1.54 \pm 0.34 \times 10^{-3}$ & \textbf{8.89} & \textbf{24.34} & 0.070 \\
10R (6+2+2) & \textsf{RB-Cascade} & $2^{26}$ & $1.22 \pm 0.34 \times 10^{-3}$ & 7.04          & 25.01          & 0.083 \\
\bottomrule
\end{tabular}%
}
\vspace{3pt}
\parbox{\textwidth}{\scriptsize \emph{Note:} Random-key-per-pair model on independent test streams; $|\hat{\varepsilon}_{\mathrm{gap}}/\widehat{\Adv}|$ is the combined relative prediction gap. Entries with $Z < 5$ are marked \emph{below thr.} At 10R, \textsf{RB-Bridge} (8+2) and \textsf{RB-Cascade} (6+2+2) attain $p = 3.0 \times 10^{-19}$ ($R^2 = 0.9822$) and $p = 9.3 \times 10^{-13}$ ($R^2 = 0.9561$), respectively; nested-prefix $\sqrt{N}$ trajectories are plotted in Figure~\ref{fig:present_u5}.}
\end{table}

In the 7- and 8-round regime, \textsf{E2E} converges readily and \textsf{RB-Bridge} yields modest gains. A sharp separation appears at 9 standard rounds: \textsf{E2E} crosses $5\sigma$ under the 7+2 run ($Z = 6.53$, $N_{\mathrm{req}} = 2^{21.23}$) but falls below threshold in the 6+3 run ($Z = 2.01$), whereas \textsf{RB-Bridge} reaches $Z = 16.55$ and reduces the projected pair budget by $6.4\times$ to $2^{18.55}$.

At 10 standard rounds (Table~\ref{tab:present_scaling}), \textsf{E2E} collapses to noise ($Z = 0.70$ at $N_{\mathrm{test}} = 2^{26}$). By contrast, single-hop \textsf{RB-Bridge} (8+2) attains $Z = 8.89$ ($p = 3.0 \times 10^{-19}$, projected $N_{\mathrm{req}} = 2^{24.34}$), tracking $\sqrt{N}$ scaling across nested sample prefixes ($R^2 = 0.9822$) with a $7.0\%$ combined prediction gap. Consistent with Proposition~\ref{prop:dpi} (Regime~II), because 8-round PRESENT remains directly learnable, single-hop 8+2 outperforms two-hop \textsf{RB-Cascade} (6+2+2, $Z = 7.04$, $N_{\mathrm{req}} = 2^{25.01}$) by $0.67$~bits, directly reflecting the multi-hop compression cost $\Delta_{\mathrm{DPI}}$.

\subsection{GIFT-64-128 (6--9 Rounds)}

\begin{figure}[!htb]
  \centering
  \subfloat[GIFT-64-128 scaling and 8R $2^{26}$ nested-prefix $\sqrt{N}$ curves.]{%
    \begin{minipage}[t]{0.49\textwidth}
      \includepaperfig{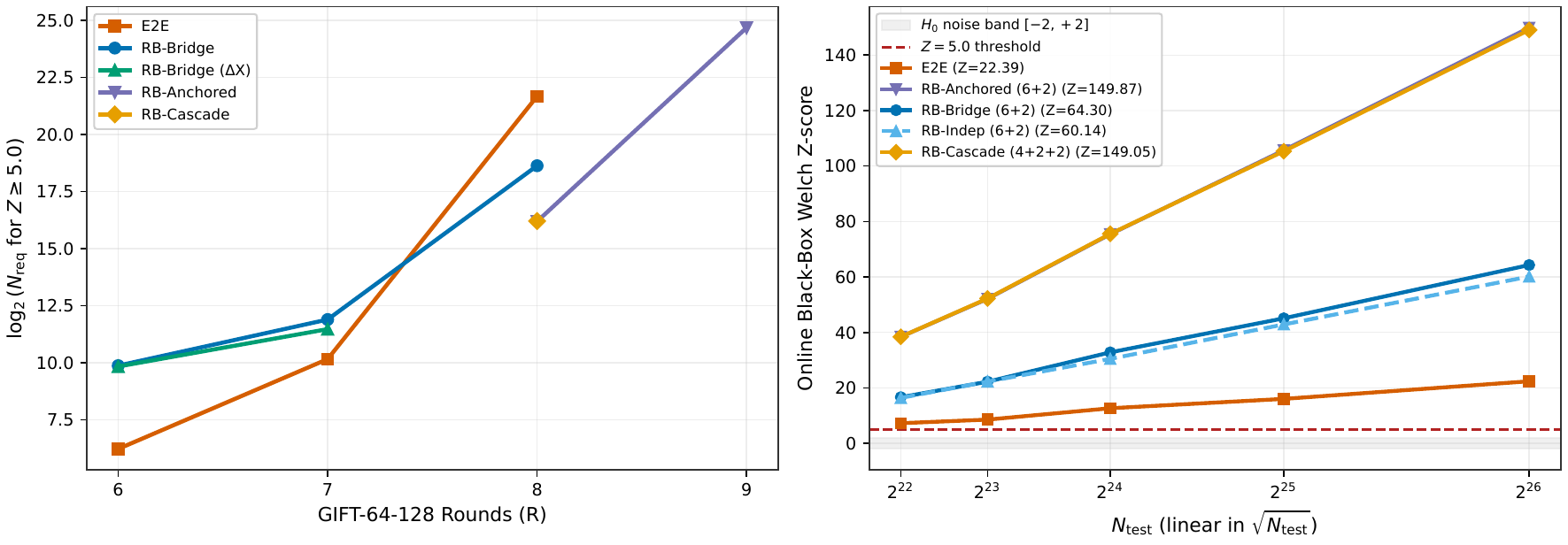}{\textwidth}{GIFT-64 round scaling and 8R $\sqrt{N}$ evaluation.}
    \end{minipage}%
  }\hfill
  \subfloat[SPECK32/64 scaling and 8R nested-prefix $\sqrt{N}$ curves.]{%
    \begin{minipage}[t]{0.49\textwidth}
      \includepaperfig{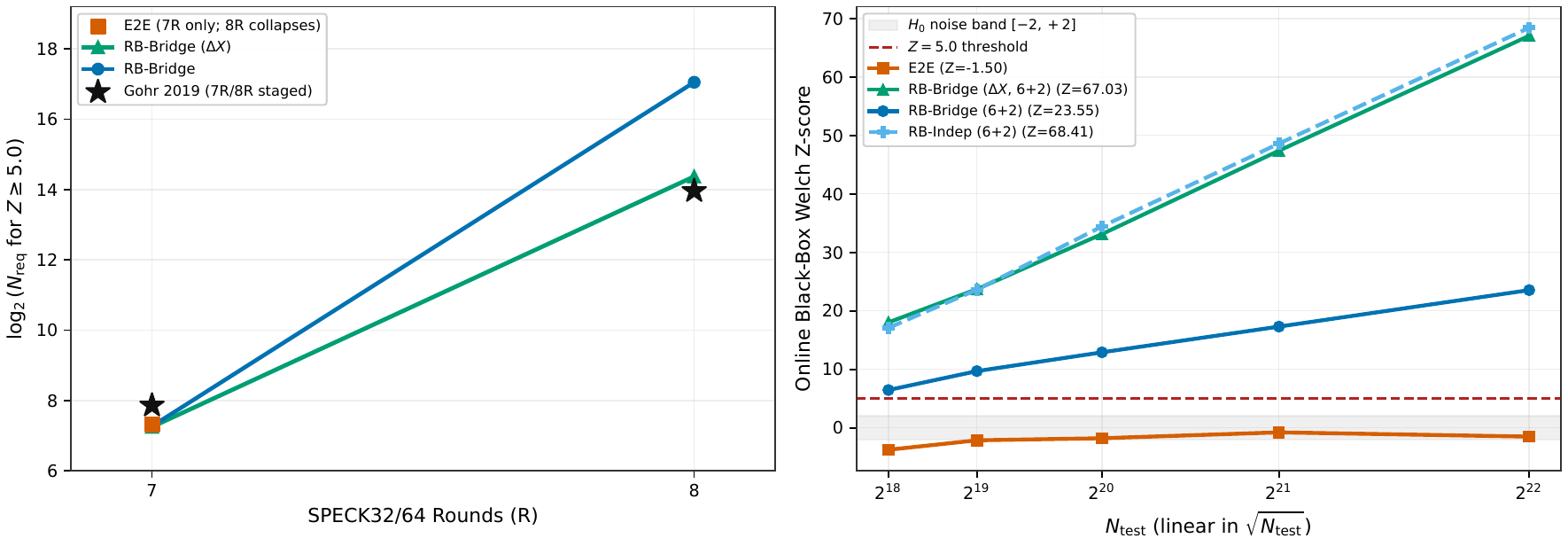}{\textwidth}{SPECK32/64 7R--9R scaling and 8R $\sqrt{N}$ curves.}
    \end{minipage}%
  }
  \caption{Cross-cipher evaluation on (a) GIFT-64-128 and (b) SPECK32/64. Complexity panels (left of each subfigure) plot only configurations exceeding the $Z \ge 5$ threshold: on 9R GIFT-64-128, only \textsf{RB-Anchored} ($\Delta X$, 7+2) crosses $5\sigma$ ($Z = 7.90$), whereas state-pair variants and \textsf{E2E} remain below threshold; on SPECK32/64, all tested 9R configurations remain below threshold within $2^{26}$ pairs.}
  \label{fig:cross_scaling}
\end{figure}

\begin{figure}[!htb]
  \centering
  \includepaperfig{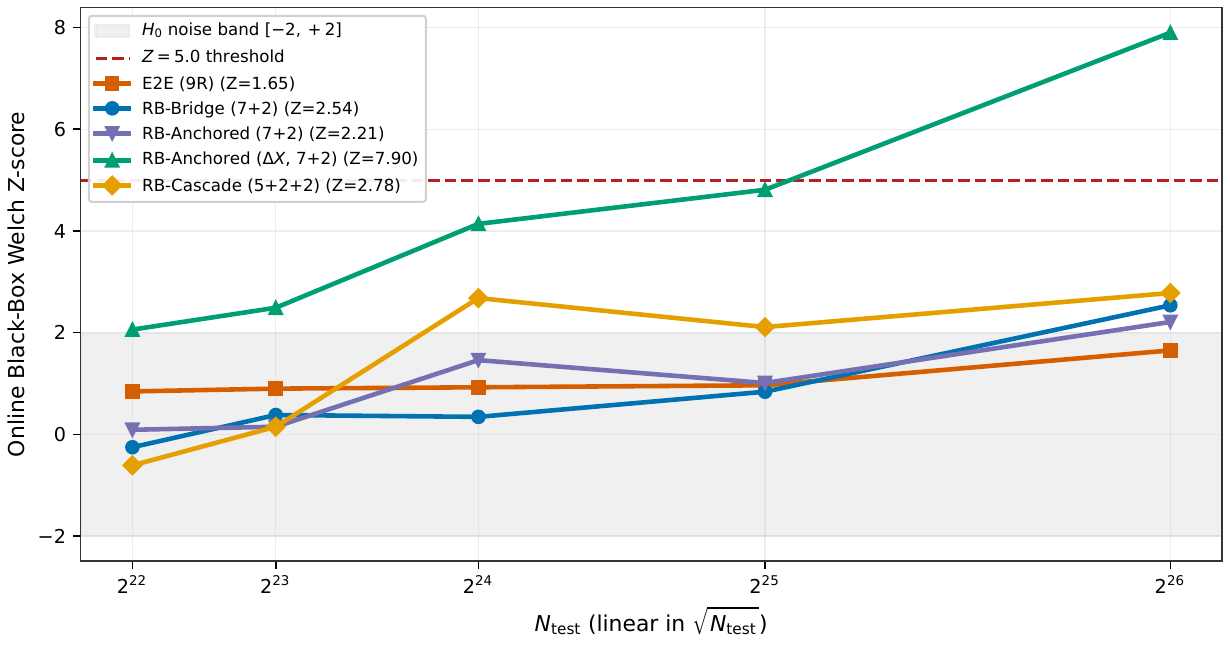}{0.74\textwidth}{GIFT-64 9-round nested-prefix $\sqrt{N}$ scaling up to $N_{\mathrm{test}}=2^{26}$.}
  \caption{GIFT-64-128 9-round nested-prefix $\sqrt{N}$ scaling ($2^{22}\to 2^{26}$) on the independent $2^{26}$ test stream.}
  \label{fig:gift_9r}
\end{figure}

Using the screened input difference $\Delta_{\mathrm{in,\,GIFT}}^* = \texttt{0x00E0000000000000}$ (nibble~13 set to \texttt{0xE}), Table~\ref{tab:gift} and Figures~\ref{fig:cross_scaling}a and~\ref{fig:gift_9r} evaluate GIFT-64-128 across 6 to 9 rounds. In shallow 6- and 7-round experiments, rare high-probability differential hulls induce heavy right-tail outliers in raw linear scores ($\mathrm{ExKurt} > 10^3$), depressing raw Welch $Z$ relative to \textsf{E2E} despite matching ROC-AUC. Fitting a monotonic Platt or $\tanh$ post-calibration on Val-Pred recovers Welch $Z$ by $2.63\times$--$2.83\times$ at 6R and $1.73\times$--$2.59\times$ at 7R (reaching $Z = 301.15$, $10.18$~bits on 7R 5+2), whereas multi-round diffusion naturally Gaussianizes the scores at 8R and 9R ($1.00\times$ gain; Appendix~\ref{app:calibration}).

At 8 rounds, \textsf{E2E} suffers severe gradient attenuation ($Z = 22.39$, $N_{\mathrm{req}} = 2^{21.67}$). Both $E_1$-anchored \textsf{RB-Anchored} (6+2) and two-hop \textsf{RB-Cascade} (4+2+2) reach $Z = 149.87$ and $149.05$ ($R^2 = 0.9998$, prediction gap $\le 2.6\%$), cutting the projected pair budget by $44.8\times$ to $2^{16.19}$. Consistent with Proposition~\ref{prop:shortcut}, unconstrained bidirectional training with $\beta = 1.5$ (\textsf{RB-Bridge}, $Z = 64.30$) trails both anchored and frozen-Hop-1 variants by $2.33\times$ in $Z$-score because GIFT-64's 32 unwhitened bits $(b_2, b_3)$ create low-diffusion shortcuts across $E_2$.

At 9 rounds ($N_{\mathrm{test}} = 2^{26}$, Table~\ref{tab:gift} and Figure~\ref{fig:gift_9r}), \textsf{E2E} fails to cross threshold ($Z = 1.65$), and state-pair bridges remain attenuated ($Z = 2.21$--$2.78$) by the 32 key-randomized bits $(b_0, b_1)$ and 32 unwhitened bits $(b_2, b_3)$. Restricting the $E_1$-anchored bridge to intermediate differences $\Delta X$ (\textsf{RB-Anchored} ($\Delta X$), 7+2) removes both sources of nuisance variance and crosses $5\sigma$ at $Z = 7.90$ ($p = 1.4 \times 10^{-15}$, projected $N_{\mathrm{req}} = 2^{24.68}$, $R^2 = 0.9727$), extending single-key neural distinguishing one round beyond our \textsf{E2E} baseline and two rounds beyond the 7-round distinguisher of Xu et al.~\cite{xu2025optimal}.

\begin{table}[!htb]
\centering
\caption{Black-box evaluation on GIFT-64-128 .}
\label{tab:gift}
\resizebox{\textwidth}{!}{%
\begin{tabular}{@{}clcccccc@{}}
\toprule
Rounds (Split) & Method & $N_{\mathrm{test}}$ & Bridge Input & $\widehat{\SNR} \pm 95\%\text{ CI}$ & Welch $Z$ & $\log_2(N_{\mathrm{req}})$ & $|\hat{\varepsilon}_{\mathrm{gap}}/\widehat{\Adv}|$ \\
\midrule
6R (4+2) & \textsf{E2E}       & $2^{20}$ & N/A        & $8.192 \pm 0.028 \times 10^{-1}$ & 593.16 & 6.22  & N/A   \\
6R (4+2) & \textsf{RB-Bridge} & $2^{20}$ & $\Delta X$ & $2.342 \pm 0.027 \times 10^{-1}$ & 169.59 & 9.83  & 0.008 \\
6R (4+2) & \textsf{RB-Bridge} & $2^{20}$ & $(X, X')$  & $2.312 \pm 0.027 \times 10^{-1}$ & 167.38 & 9.87  & 0.016 \\
\midrule
7R (5+2) & \textsf{E2E}       & $2^{22}$ & N/A        & $2.093 \pm 0.014 \times 10^{-1}$ & 303.14 & 10.16 & N/A   \\
7R (5+2) & \textsf{RB-Bridge} & $2^{22}$ & $\Delta X$ & $1.328 \pm 0.014 \times 10^{-1}$ & 192.30 & 11.47 & 0.033 \\
7R (5+2) & \textsf{RB-Bridge} & $2^{22}$ & $(X, X')$  & $1.148 \pm 0.014 \times 10^{-1}$ & 166.20 & 11.89 & 0.030 \\
\midrule
8R (8R)    & \textsf{E2E}         & $2^{26}$ & N/A       & $3.87 \pm 0.34 \times 10^{-3}$   & 22.39          & 21.67          & N/A   \\
8R (6+2)   & \textsf{RB-Anchored} & $2^{26}$ & $(X, X')$ & $2.587 \pm 0.034 \times 10^{-2}$ & \textbf{149.87} & \textbf{16.19} & 0.021 \\
8R (4+2+2) & \textsf{RB-Cascade}  & $2^{26}$ & $(X, X')$ & $2.573 \pm 0.034 \times 10^{-2}$ & 149.05         & 16.20          & 0.026 \\
8R (6+2)   & \textsf{RB-Bridge}   & $2^{26}$ & $(X, X')$ & $1.110 \pm 0.034 \times 10^{-2}$ & 64.30          & 18.63          & 0.005 \\
\midrule
9R (9R)    & \textsf{E2E}         & $2^{26}$ & N/A        & $2.85 \pm 3.38 \times 10^{-4}$ & 1.65          & below thr.     & N/A \\
9R (7+2)   & \textsf{RB-Bridge}   & $2^{26}$ & $(X, X')$  & $4.38 \pm 3.38 \times 10^{-4}$ & 2.54          & below thr.     & 1.496 \\
9R (7+2)   & \textsf{RB-Anchored} & $2^{26}$ & $(X, X')$  & $3.82 \pm 3.38 \times 10^{-4}$ & 2.21          & below thr.     & 1.336 \\
9R (5+2+2) & \textsf{RB-Cascade}  & $2^{26}$ & $(X, X')$  & $4.80 \pm 3.38 \times 10^{-4}$ & 2.78          & below thr.     & 7.233 \\
9R (7+2)   & \textsf{RB-Anchored} & $2^{26}$ & $\Delta X$ & $1.36 \pm 0.34 \times 10^{-3}$ & \textbf{7.90} & \textbf{24.68} & 0.295 \\
\bottomrule
\end{tabular}%
}
\vspace{3pt}
\parbox{\textwidth}{\scriptsize \emph{Note:} Random-key-per-pair model on independent test streams. Raw linear matched-filter scores are reported for direct prediction-gap verification; shallow heavy-tail Platt calibration is detailed in Appendix~\ref{app:calibration}. At 9R, \textsf{RB-Anchored} ($\Delta X$, 7+2) attains $p = 1.4 \times 10^{-15}$ and $R^2(Z, \sqrt{N}) = 0.9727$; nested-prefix $\sqrt{N}$ trajectories are plotted in Figure~\ref{fig:gift_9r}.}
\end{table}

\subsection{SPECK32/64 (7--9 Rounds)}

We evaluate SPECK32/64 under Gohr's input difference $\Din = \allowbreak(\texttt{0x0040}, \texttt{0x0000})$ \cite{gohr2019improving} without staged pre-training (Table~\ref{tab:speck_78r} and Figure~\ref{fig:cross_scaling}b). At 7 rounds, bridged models slightly outperform \textsf{E2E} ($Z = 414.65$ vs.\ $407.04$, $N_{\mathrm{req}} = 2^{7.25}$). At 8 rounds, \textsf{E2E} collapses to random guessing ($Z = -0.05$). Whereas Gohr~\cite{gohr2019improving} required manual 7-round pre-training and tailored learning-rate schedules to reach $\mathrm{ACC} \approx 0.514$ (corresponding via $\SNR_{\mathrm{bin}} = 4(\mathrm{ACC}-0.5)$ to $N_{\mathrm{req}} \approx 2^{13.96}$), curriculum-free \textsf{RB-Bridge} ($\Delta X$, 6+2) converges from scratch to $Z = 70.37$ ($N_{\mathrm{req}} = 2^{14.37}$, prediction gap $0.48\%$). State-pair \textsf{RB-Bridge} (6+2) reaches a lower $Z = 27.80$ ($2^{17.05}$ pairs), and 3-round ARX tails (5+3) remain below threshold ($Z \le 1.01$), indicating that short tails $r_2 \in \{1, 2\}$ are preferable for modular-addition ciphers.

At 9 rounds (Appendix Table~\ref{tab:speck_9r}), keyless right-branch peeling and asymmetric 6+2+1 / 8+1 splits enable $E_2$ optimization ($\mathrm{mean}(c_2) = 0.5702$ and $0.9899$, with a $14.09\times$ Step-0 $\GradSNR$ gain). Within $N_{\mathrm{test}} = 2^{26}$ pairs, however, none of the tested 9-round models crosses $Z \ge 5$ under the speck64 key schedule: \textsf{RB-Cascade} (6+2+1) reaches $Z = 0.84$, \textsf{RB-Bridge} (8+1) reaches $Z = 0.03$, \textsf{E2E} reaches $Z = 0.61$, and independent-subkey \textsf{RB-Indep} attains $Z = 1.52$. While SPECK32's 32-bit block size limits fixed-key distinguishing to $2^{31}$ plaintext pairs for a fixed $\Din$, our evaluation establishes that the tested 9-round configurations do not exceed $Z \ge 5$ within $2^{26}$ random-key pairs.

\begin{table}[!htb]
\centering
\caption{Curriculum-free black-box evaluation on SPECK32/64.}
\label{tab:speck_78r}
\resizebox{\textwidth}{!}{%
\begin{tabular}{@{}clccccccc@{}}
\toprule
Rounds (Split) & Method & $N_{\mathrm{test}}$ & Key Mode & Bridge Input & $\widehat{\SNR} \pm 95\%\text{ CI}$ & Welch $Z$ & $\log_2(N_{\mathrm{req}})$ & $|\hat{\varepsilon}_{\mathrm{gap}}/\widehat{\Adv}|$ \\
\midrule
7R (5+2) & \textsf{E2E}       & $2^{20}$ & speck64 & N/A        & $5.622 \pm 0.028 \times 10^{-1}$ & 407.04          & 7.31           & N/A   \\
7R (5+2) & \textsf{RB-Bridge} & $2^{20}$ & speck64 & $\Delta X$ & $5.727 \pm 0.028 \times 10^{-1}$ & \textbf{414.65} & \textbf{7.25}  & 0.036 \\
7R (5+2) & \textsf{RB-Bridge} & $2^{20}$ & speck64 & $(X, X')$  & $5.688 \pm 0.028 \times 10^{-1}$ & 411.83          & 7.27           & 0.024 \\
7R (5+2) & \textsf{RB-Indep}  & $2^{20}$ & indep.  & $(X, X')$  & $5.658 \pm 0.028 \times 10^{-1}$ & 409.68          & 7.29           & 0.029 \\
\midrule
8R (6+2) & \textsf{E2E}       & $2^{22}$ & speck64 & N/A        & $-0.04 \pm 1.35 \times 10^{-3}$ & $-0.05$         & below thr.     & N/A   \\
8R (6+2) & \textsf{RB-Bridge} & $2^{22}$ & speck64 & $\Delta X$ & $4.859 \pm 0.135 \times 10^{-2}$ & \textbf{70.37}  & \textbf{14.37} & 0.005 \\
8R (6+2) & \textsf{RB-Bridge} & $2^{22}$ & speck64 & $(X, X')$  & $1.920 \pm 0.135 \times 10^{-2}$ & 27.80           & 17.05          & 0.114 \\
8R (6+2) & \textsf{RB-Indep}  & $2^{22}$ & indep.  & $(X, X')$  & $4.579 \pm 0.135 \times 10^{-2}$ & 66.31           & 14.54          & 0.007 \\
\midrule
8R (5+3) & \textsf{RB-Anchored} & $2^{22}$ & speck64 & $(X, X')$ & $0.70 \pm 1.35 \times 10^{-3}$ & 1.01            & below thr.     & 0.130 \\
8R (5+3) & \textsf{RB-Bridge}   & $2^{22}$ & speck64 & $(X, X')$ & $0.11 \pm 1.35 \times 10^{-3}$ & 0.16            & below thr.     & 2.493 \\
\bottomrule
\end{tabular}%
}
\end{table}

\subsection{Comparison with Classical and External Neural Baselines}
\label{sec:external_baselines}

To separate the contribution of privileged bridging from our backbone choices and compare against non-neural statistics, we evaluate four additional baseline families under identical input differences $\Din$, the same random-key-per-pair model, and disjoint Val-Fit/Test splits (up to $N_{\mathrm{test}} = 2^{26}$):
\begin{enumerate}[leftmargin=1.8em,itemsep=2pt]
  \item \emph{MILP single-trail proxies and published bounds:} Using HiGHS via \texttt{scipy.optimize.milp} (60s time limit), we solve for the highest single differential characteristic probability $p^*$ within our fixed-$\Din$ MILP model and report the single-trail proxy $25/p^*$ (for a characteristic $\Din \to \Delta_{\mathrm{out}}$ with $p^* \gg 2^{-n}$, counting exact matches reaches expected $Z \approx \sqrt{N p^*} = 5$ at $N \approx 25/p^*$). Optimality is proved within this fixed-$\Din$ model for 7--8R PRESENT, 6--8R GIFT, and 7--8R SPECK. Where the 60s solver times out and returns a feasible trail (9--10R PRESENT), minimizing $-\log_2 p$ yields an upper bound on $25/p^*$. We therefore also cite published global single-characteristic bounds: for PRESENT-64, $\ge 20$ active S-boxes over 10 rounds~\cite{bogdanov2007present} implies $p^* \le 2^{-40}$, while optimal 9R/10R trails achieve $2^{-36}$/$2^{-41}$~\cite{wang2008present,sun2014milp} (proxies $2^{40.64}$/$2^{45.64}$); for 9R GIFT-64, $\ge 18$ active S-boxes~\cite{banik2017gift} implies $p^* \le 2^{-36}$ (proxy $\ge 2^{40.64}$), with optimal trails reaching $2^{-42}$~\cite{zhu2019gift} (proxy $2^{46.64}$). Note that single-trail proxies do not account for full differential hulls, truncated differentials, or multi-trail distinguishers.
  \item \emph{Classical statistical baselines:} Single-bit differential-linear (1-Bit DL), truncated-nibble active-count (Trunc-Nibble), and all-bit Fisher linear discriminant (Linear LDA).
  \item \emph{External end-to-end architectures:} GohrResNet~\cite{gohr2019improving} and DBitNet~\cite{bellini2023autond} trained end-to-end under the same sample budget.
  \item \emph{Transfer to DBitNet:} Replacing DBitNet's binary BCE head with our $d=16$ $L^2(Q)$ Rao-Blackwell regression objective while keeping its convolutional backbone unchanged.
\end{enumerate}

\begin{figure}[!htb]
  \centering
  \includepaperfig{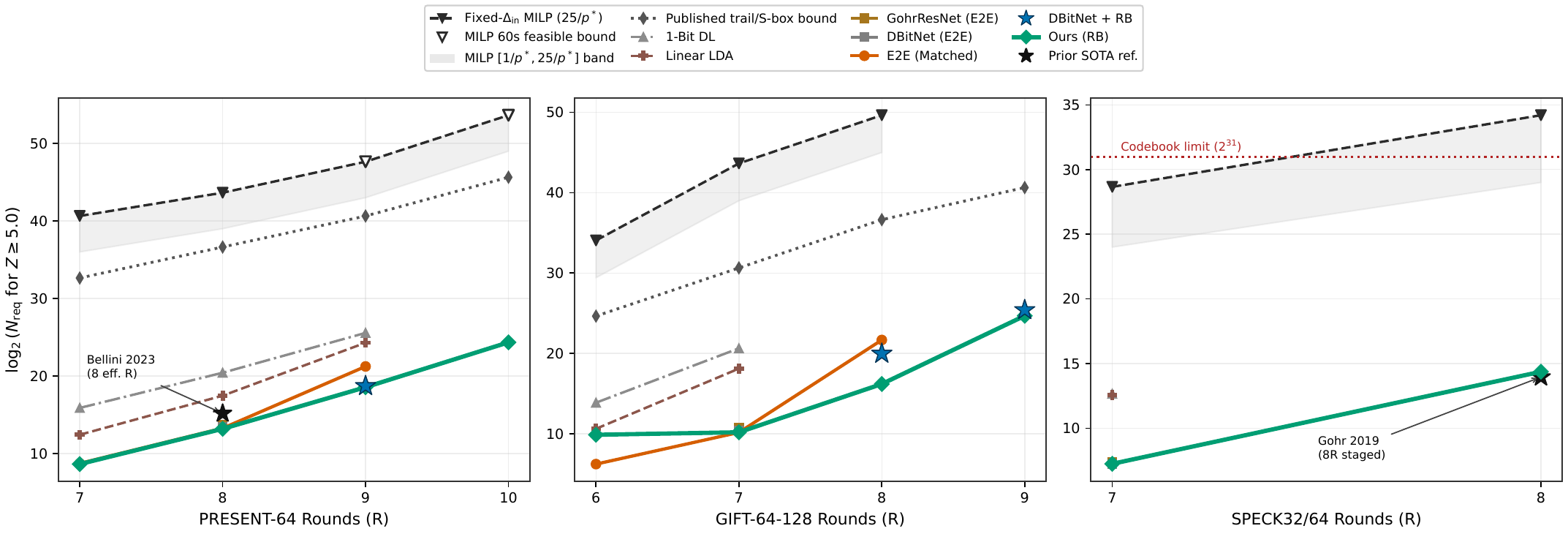}{\textwidth}{Projected pair-budget comparison across PRESENT-64, GIFT-64-128, and SPECK32/64 against MILP single-trail proxies, classical baselines, GohrResNet, DBitNet, and bridged DBitNet.}
  \caption{Projected pair-budget comparison across all three ciphers.}
  \label{fig:master_comparison}
\end{figure}

\begin{figure}[!htb]
  \centering
  \includepaperfig{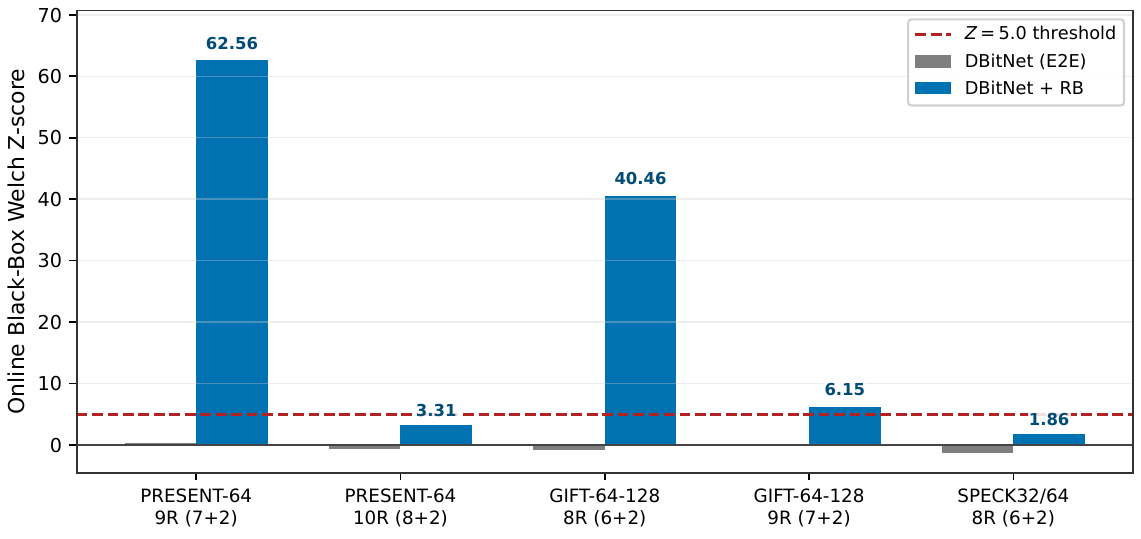}{0.74\textwidth}{Backbone-agnostic transfer comparing end-to-end DBitNet against DBitNet trained with the $L^2(Q)$ Rao-Blackwell objective.}
  \caption{Transfer of the $L^2(Q)$ Rao-Blackwell objective to unmodified DBitNet (online Welch $Z$-score).}
  \label{fig:plugin_dbitnet}
\end{figure}

Results are summarized in Table~\ref{tab:master_comparison} and Figures~\ref{fig:master_comparison} and~\ref{fig:plugin_dbitnet}.

\paragraph{Classical Baselines.}
Against proved-optimal fixed-$\Din$ MILP single-trail proxies, 8R GIFT-64 requires $2^{49.64}$ pairs versus our $2^{16.19}$, and 8R SPECK32 requires $2^{34.20}$ versus our $2^{14.37}$. At 10R PRESENT-64 and 9R GIFT-64, our projected budgets ($2^{24.34}$ and $2^{24.68}$) remain more than $2^{21}\times$ and $2^{15.9}\times$ below the published global single-characteristic proxies ($2^{45.64}$~\cite{sun2014milp} and $\ge 2^{40.64}$~\cite{banik2017gift}, respectively). Among the tested statistical distinguishers, 1-Bit DL and Linear LDA remain below threshold ($|Z| < 1.9$) on 10R PRESENT, 8--9R GIFT, and 8R SPECK. Trunc-Nibble trails our method by $11\times$ on 9R PRESENT ($2^{22.01}$ vs.\ $2^{18.55}$) and $200\times$ on 8R GIFT ($2^{23.84}$ vs.\ $2^{16.19}$), and falls below threshold at 10R PRESENT ($Z = -0.21$) and 9R GIFT ($Z = 0.69$). Systematic comparison with full differential clusters and stronger truncated-differential distinguishers under the same key model is left for future work.

\paragraph{External End-to-End Architectures.}
Both GohrResNet and DBitNet converge on shallow rounds (8R PRESENT, 7R GIFT, 7R SPECK) but fail to cross threshold ($|Z| \le 1.90$) at 9--10R PRESENT, 8--9R GIFT, and 8R SPECK, confirming that the training wall is an optimization bottleneck rather than an artifact of a specific backbone.

\paragraph{Transfer to DBitNet.}
Applying our $L^2(Q)$ objective to unmodified DBitNet lifts it past the end-to-end ceiling across ciphers (Figure~\ref{fig:plugin_dbitnet}). On 9R PRESENT-64, DBitNet improves from $Z = 0.24$ to $Z = 62.56$ at $N_{\mathrm{test}} = 2^{26}$ ($N_{\mathrm{req}} = 2^{18.71}$, prediction gap $0.9\%$, $R^2 = 0.9995$), and on 10R PRESENT from $-0.64$ to $3.31$ (below $Z=5$ at $2^{26}$, $R^2 = 0.8703$). On GIFT-64-128, DBitNet rises from $-0.80$ to $Z = 40.46$ ($2^{19.97}$, $R^2 = 0.9987$) at 8R and crosses $5\sigma$ at 9R ($Z = 6.15$, $2^{25.40}$, $R^2 = 0.9759$, vs.\ \textsf{E2E} $-0.15$). On 8R SPECK32, bridged DBitNet reaches $Z = 1.86$ (vs.\ \textsf{E2E} $-1.27$) compared with $Z = 70.37$ for our ARX-matched backbone, indicating that bridging removes the optimization barrier while cipher-aligned inductive bias governs asymptotic SNR efficiency.

\begin{table}[!htb]
\centering
\caption{Comparison against classical and external neural baselines (projected $N_{\mathrm{req}}$ for $Z \ge 5$).}
\label{tab:master_comparison}
\resizebox{\textwidth}{!}{%
\begin{tabular}{@{}llccccccc@{}}
\toprule
Cipher & Round & Single-Trail ($25/p^*$) & 1-Bit DL & Linear LDA & GohrResNet (\textsf{E2E}) & DBitNet (\textsf{E2E}) & DBitNet + \textsf{RB} & Ours (\textsf{RB}) \\
\midrule
PRESENT-64 & 7R & $2^{40.64}$ & $2^{15.88}$ & $2^{12.42}$ & --- & --- & --- & \textbf{$2^{8.63}$} \\
PRESENT-64 & 8R & $2^{43.64}$ & $2^{20.42}$ & $2^{17.46}$ & $2^{13.69}$ & $2^{13.43}$ & --- & \textbf{$2^{13.18}$} \\
PRESENT-64 & 9R & $\le 2^{47.64\dagger}$ & $2^{25.56}$ & $2^{24.29}$ & below thr. ($Z=0.51$) & below thr. ($Z=0.24$) & $2^{18.71}$ & \textbf{$2^{18.55}$} \\
PRESENT-64 & 10R & $\le 2^{53.64\dagger}$ & below thr. ($Z=0.31$) & below thr. ($Z=-0.13$) & below thr. ($Z=1.90$) & below thr. ($Z=-0.64$) & below thr. ($Z=3.31$) & \textbf{$2^{24.34}$} \\
\midrule
GIFT-64-128 & 6R & $2^{34.06}$ & $2^{13.86}$ & $2^{10.62}$ & --- & --- & --- & \textbf{$2^{9.87}$} \\
GIFT-64-128 & 7R & $2^{43.64}$ & $2^{20.63}$ & $2^{18.11}$ & $2^{10.77}$ & $2^{10.41}$ & --- & \textbf{$2^{10.18}$} \\
GIFT-64-128 & 8R & $2^{49.64}$ & below thr. ($Z=0.97$) & below thr. ($Z=0.95$) & below thr. ($Z=-0.83$) & below thr. ($Z=-0.80$) & $2^{19.97}$ & \textbf{$2^{16.19}$} \\
GIFT-64-128 & 9R & $\ge 2^{40.64\ddagger}$ & below thr. ($Z=-0.53$) & below thr. ($Z=-0.58$) & below thr. ($Z=0.87$) & below thr. ($Z=-0.15$) & $2^{25.40}$ & \textbf{$2^{24.68}$} \\
\midrule
SPECK32/64 & 7R & $2^{28.66}$ & $2^{12.66}$ & $2^{12.56}$ & $2^{7.35}$ & \textbf{$2^{7.23}$} & --- & $2^{7.25}$ \\
SPECK32/64 & 8R & $2^{34.20}$ & below thr. ($Z=1.84$) & below thr. ($Z=0.11$) & below thr. ($Z=0.76$) & below thr. ($Z=-1.27$) & below thr. ($Z=1.86$) & \textbf{$2^{14.37}$} \\
\bottomrule
\end{tabular}%
}
\smallskip
\parbox{\textwidth}{\scriptsize \emph{Note:} Lower is better; runs with $Z < 5$ at $N_{\mathrm{test}}$ ($2^{20}$ for 7R SPECK, $2^{22}$ for 7--8R PRESENT, 6--7R GIFT, 8R SPECK, and 9R external \textsf{E2E} PRESENT, and $2^{26}$ for deep rounds) are marked \emph{below thr.} $\dagger$: 60s fixed-$\Din$ MILP timeout feasible upper bound on $25/p^*$ (published global-optimal PRESENT 9R/10R characteristics give $2^{40.64}$/$2^{45.64}$~\cite{wang2008present,sun2014milp}); $\ddagger$: 60s MILP timeout, showing published active-S-box lower bound on $25/p^*$ ($\ge 18$ active S-boxes~\cite{banik2017gift} $\implies 25/p^* \ge 2^{40.64}$; optimal 9R characteristic $2^{-42}$~\cite{zhu2019gift} gives $2^{46.64}$). All other MILP entries are proved optimal for a single characteristic in the fixed-$\Din$ model.}
\end{table}

\subsection{Gradient SNR Analysis and Structural Ablations}
\label{sec:mechanisms}

\begin{figure}[!htb]
  \centering
  \subfloat[PRESENT-64 7R--10R Step-0 and converged $\GradSNR$.]{%
    \begin{minipage}[t]{0.49\textwidth}
      \includepaperfig{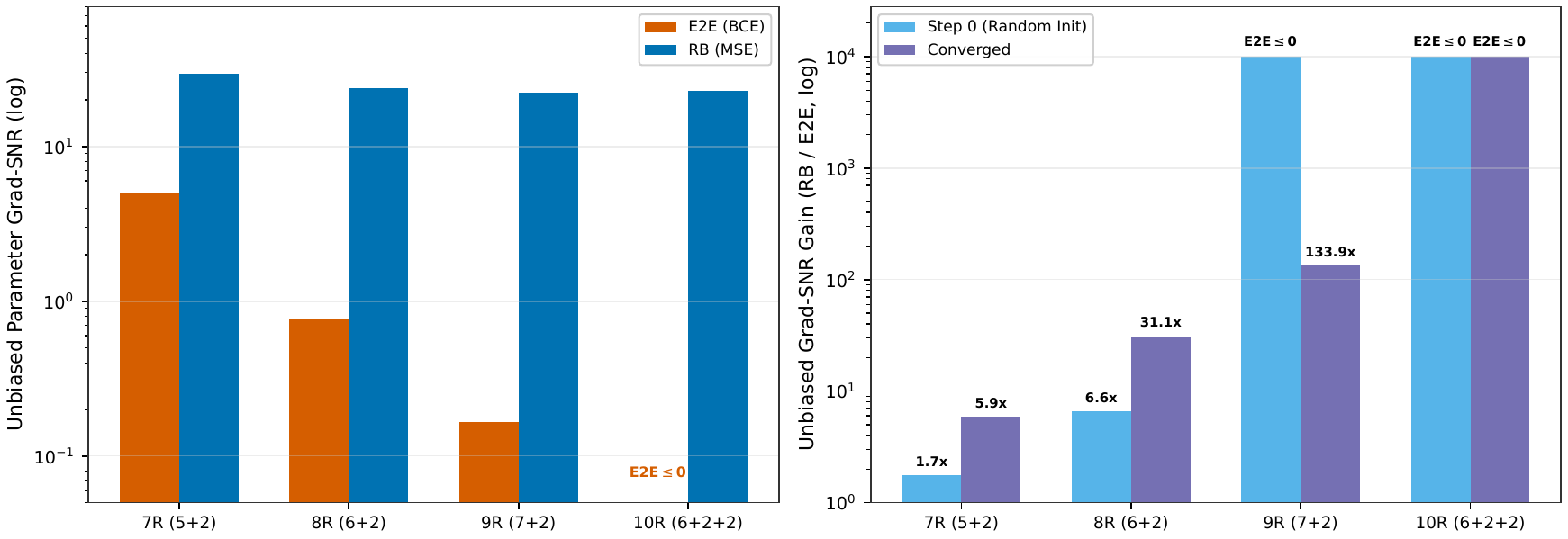}{\textwidth}{PRESENT-64 7R--10R Step-0 vs.\ converged unbiased $\GradSNR$.}
    \end{minipage}%
  }\hfill
  \subfloat[Learned $\mathbf{g}_\phi$ bit/nibble saliency on PRESENT-64.]{%
    \begin{minipage}[t]{0.49\textwidth}
      \includepaperfig{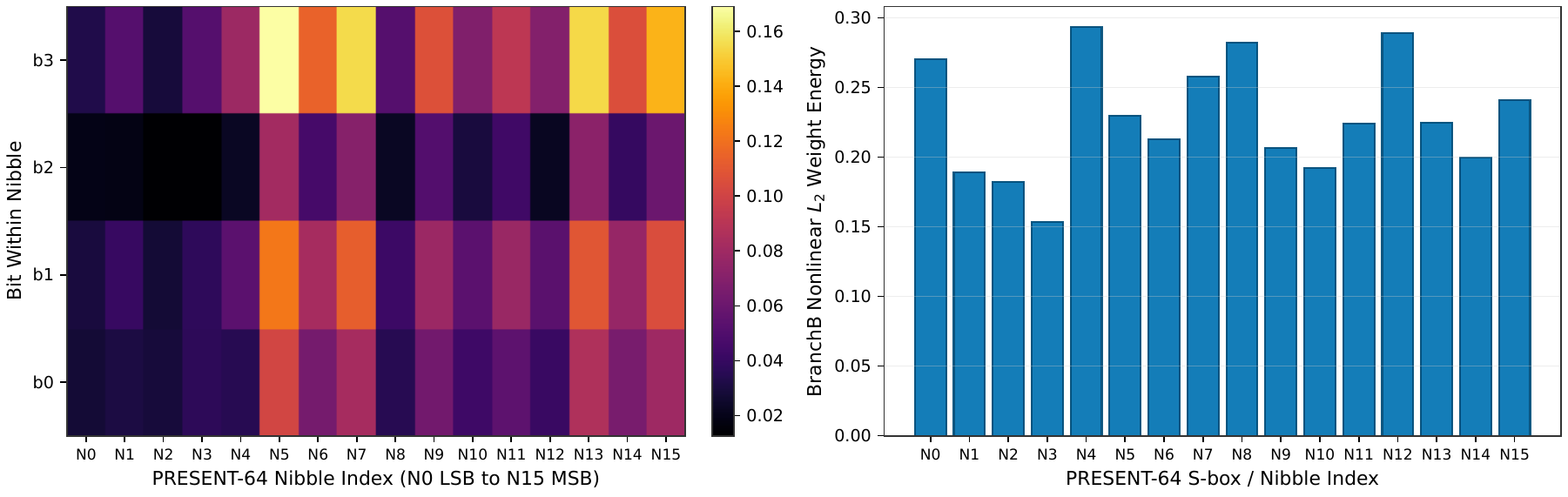}{\textwidth}{Learned bridge bit saliency map recovering modulo-4 \texttt{pLayer} periodicity.}
    \end{minipage}%
  }
  \caption{(a) Depth-invariant Rao-Blackwell $\GradSNR$ vs.\ exponentially decaying \textsf{E2E} $\GradSNR$; (b) learned bridge saliency recovering PRESENT's modulo-4 \texttt{pLayer} periodicity and S-box LSB bias.}
  \label{fig:gradsnr}
\end{figure}

\paragraph{Unbiased Gradient SNR (Theorem~\ref{thm:gradsnr}).}
Using the unbiased pairwise U-statistic estimator of Lemma~\ref{lem:ustat} (Appendix~\ref{app:ustat}) to eliminate the $1/\sqrt{M}$ finite-batch noise floor, Table~\ref{tab:gradsnr} and Figure~\ref{fig:gradsnr}a compare mini-batch $\GradSNR$ ($M=64, B=16384$) at identical random initialization (Step~0) and converged states. Because BCE and MSE have different raw gradient scales, we report both $\mathrm{Gain} = \GradSNR_{\mathrm{RB}} / \GradSNR_{\mathrm{E2E}}$ and $\mathrm{Gain}^2$, which gives the effective mini-batch size reduction required to match the same $\GradSNR$. On PRESENT-64 and SPECK32/64, inner-product target-supervision gradients on shared backbones show that \textsf{E2E} $\GradSNR$ decays exponentially and submerges beneath zero at 9--10R PRESENT, whereas Rao-Blackwell $\GradSNR$ remains nearly depth-invariant ($\approx 0.37$--$0.43$ at Step~0 and $\approx 22$--$29$ at convergence, reaching a $133.89\times$ gain at 9R). A controlled full-loss audit across 6R--9R GIFT-64 comparing independently trained \textsf{E2E} BCE gradients against $E_1$-anchored \textsf{RB} MSE gradients on identical backbones (removing architecture and $(b_2,b_3)$ shortcut confounds; Appendix~\ref{app:ustat}) exhibits the same transition: at 8R, converged full-loss $\GradSNR$ increases by $6.37\times$ ($0.1109$ vs.\ $0.0174$, a $40.6\times$ effective batch-size reduction), and at 9R \textsf{E2E} gradients submerge ($\le 0$) while \textsf{RB} remains positive ($0.0774$).

\begin{table}[!htb]
\centering
\caption{Unbiased U-statistic mini-batch $\GradSNR$ ($M = 64, B = 16384$).}
\label{tab:gradsnr}
\resizebox{\textwidth}{!}{%
\begin{tabular}{@{}llccccc@{}}
\toprule
Cipher & Config & State & \textsf{E2E} (unbiased) & \textsf{RB} (unbiased) & Gain (\textsf{RB}/\textsf{E2E}) & Eff.\ Batch Red.\ ($\mathrm{Gain}^2$) \\
\midrule
PRESENT-64 & 7R (5+2)   & Step 0 / Conv. & 0.3244 / 4.9705          & 0.5673 / 29.3436 & 1.75$\times$ / 5.90$\times$   & 3.1$\times$ / 34.8$\times$ \\
PRESENT-64 & 8R (6+2)   & Step 0 / Conv. & 0.0643 / 0.7716          & 0.4257 / 23.9686 & 6.62$\times$ / 31.06$\times$  & 43.8$\times$ / 964.7$\times$ \\
PRESENT-64 & 9R (7+2)   & Step 0 / Conv. & submerged / 0.1653       & 0.3832 / 22.1367 & \textsf{E2E} $\le 0$ / \textbf{133.89$\times$} & --- / \textbf{17,927$\times$} \\
PRESENT-64 & 10R (6+2+2) & Step 0 / Conv. & submerged / submerged   & 0.3679 / 22.8255 & \textsf{E2E} $\le 0$ / \textsf{E2E} $\le 0$ & --- / --- \\
\midrule
GIFT-64-128 & 8R (6+2, full-loss) & Step 0 / Conv. & 1.8600 / 0.0174 & 3.3914 / 0.1109 & 1.82$\times$ / \textbf{6.37$\times$} & 3.3$\times$ / \textbf{40.6$\times$} \\
GIFT-64-128 & 9R (7+2, full-loss) & Step 0 / Conv. & 3.0542 / submerged & 3.9930 / 0.0774 & 1.31$\times$ / \textsf{E2E} $\le 0$ & 1.7$\times$ / --- \\
\midrule
SPECK32/64 & 9R (6+2+1) & Step 0 / Conv. & 0.0535 / submerged & 0.7543 / 42.9669 & \textbf{14.09$\times$} / \textsf{E2E} $\le 0$ & \textbf{198.5$\times$} / --- \\
\bottomrule
\end{tabular}%
}
\smallskip
\parbox{\textwidth}{\scriptsize \emph{Note:} PRESENT-64 and SPECK32/64 compare inner-product supervision proxy gradients on shared \textsf{RB} backbones; GIFT-64-128 compares full-loss gradients (independently trained \textsf{E2E} BCE vs.\ \textsf{RB} MSE). $\mathrm{Gain}^2$ measures effective mini-batch size reduction.}
\end{table}

\paragraph{Feature Mismatch ($r_2=3$) and Difference-Only Regularization.}
Under stronger 3-round $E_2$ diffusion on full-whitening 9R PRESENT (6+3, Table~\ref{tab:present_scaling}), bidirectional alignment (\textsf{RB-Bridge}, $Z=16.17$) outperforms both two-stage \textsf{RB-Anchored} ($14.34$) and \textsf{E2E} ($2.01$) while recovering PRESENT's modulo-4 \texttt{pLayer} bit periodicity (Figure~\ref{fig:gradsnr}b). By contrast, on ciphers lacking full-state round-key whitening, restricting the bridge input to $\Delta X$ consistently outperforms $(X, X')$. On 9R GIFT-64-128, difference-only bridging raises $Z$ from $2.21$ to $7.90$ (Table~\ref{tab:gift}) by excluding both the 32 key-randomized bits $(b_0,b_1)$ and the 32 unwhitened bits $(b_2,b_3)$. On 8R SPECK32/64, where subkeys XOR only into the left 16-bit branch, difference-only \textsf{RB-Bridge} reaches $Z = 70.37$ (prediction gap $0.5\%$) versus $Z = 27.80$ (gap $11.4\%$) for $(X, X')$ under the speck64 key schedule; under independent subkeys (\textsf{RB-Indep}, Table~\ref{tab:speck_78r}), $(X, X')$ rebounds to $Z = 66.31$ (gap $0.7\%$). Restricting $\mathbf{g}_\phi$ to $\DX$ therefore regularizes against both unwhitened shortcuts (Proposition~\ref{prop:shortcut}) and deterministic key-schedule state drift ($\bm{\delta}_{\mathrm{ks}}$ in Theorem~\ref{thm:l2q}).

\FloatBarrier
\section{Conclusion and Future Directions}
\label{sec:conclusion}

We have shown that the round ceiling of random-key-per-pair neural distinguishers is largely an optimization barrier caused by early-round label variance, rather than an absence of statistical bias. Through $L^2(Q)$ Rao-Blackwell Privileged Bridging, white-box intermediate states are converted into variance-reduced offline regression targets while online evaluation remains strictly black-box. Under the random-key-per-pair model, the framework detects $>5\sigma$ signals at 10 standard post-whitened rounds on PRESENT-64 and 9 rounds on GIFT-64-128, extending one full round beyond our matched-backbone \textsf{E2E} baselines and reducing the 8-round GIFT-64 projected pair budget by $44.8\times$. On SPECK32/64, it reaches 8 rounds without staged curricula. Across all three ciphers, it improves over our evaluated classical and external neural baselines, and transfers directly to unmodified DBitNet up to 9-round GIFT-64 ($Z = 6.15$).

Several open directions remain. First, evaluating fixed-key success rates and comparing directly against full classical differential hulls and truncated-differential distinguishers under the same key model would clarify the gap between mixture-distribution and single-key distinguishability. Second, adaptive tilt scheduling ($\beta \to 1$ after warm-up) may suppress unwhitened shortcut capture during bidirectional training on partially whitened SPNs. Third, integrating our continuous, variance-calibrated matched-filter scores $T(C, C')$ with Wrong-Key Response Profiles~\cite{gohr2019improving,bao2022enhancing} is a natural next step toward practical Bayesian key recovery. Finally, extending privileged bridging to higher-order differential and integral structures may help address 128-bit primitives such as AES-128, SKINNY-128, and GIFT-128, where two-tuple differential advantages decay rapidly.
\FloatBarrier
\bibliographystyle{splncs04}
\bibliography{references}
\FloatBarrier

\appendix

\section{Mathematical Proofs and Theoretical Extensions}
\label{app:proofs}

\subsection{Proof of Proposition~\ref{prop:whitening} (Post-Whitening Round Equivalence)}
\label{app:prop1}

\begin{proof}
Let $S: \{0,1\}^{64} \to \{0,1\}^{64}$ denote the parallel application of 16 invertible 4-bit PRESENT S-boxes and $P: \{0,1\}^{64} \to \{0,1\}^{64}$ denote the invertible bit permutation \texttt{pLayer}. Their composition $F \triangleq P \circ S$ is a public, key-independent bijection with $O(1)$-time inverse $F^{-1} = S^{-1} \circ P^{-1}$. For any plaintext pair $(P_1, P_2)$ and round keys $(K_1, \dots, K_R)$, the unwhitened $R$-round ciphertext pair satisfies
\[
  \big(F(X_{R-1} \oplus K_R),\, F(X'_{R-1} \oplus K_R)\big) = \big(F(C_1^{(R-1)}),\, F(C_2^{(R-1)})\big),
\]
where $(C_1^{(R-1)}, C_2^{(R-1)})$ is the standard post-whitened $(R-1)$-round ciphertext pair. Conversely, for $(U_1, U_2) \sim U(\{0,1\}^{64}) \times U(\{0,1\}^{64})$, $(F(U_1), F(U_2))$ remains strictly uniform on $\{0,1\}^{64} \times \{0,1\}^{64}$ since $F \times F$ is a bijection. Thus any distinguisher $\mathcal{A}$ on $R$-round unwhitened PRESENT induces $\mathcal{A}'(c_1, c_2) \triangleq \mathcal{A}(F(c_1), F(c_2))$ on $(R-1)$-round post-whitened PRESENT with identical advantage, and vice versa via $F^{-1}$.
\qed
\end{proof}

\subsection{Proofs of \texorpdfstring{Theorem~\ref{thm:l2q} and Corollary~\ref{cor:indep_keys}}{Theorem 1 and Corollary 1}}
\label{app:thm1}

\begin{proof}[of Theorem~\ref{thm:l2q}]
Because $E_2(\cdot, k_2) \times E_2(\cdot, k_2)$ is a bijection on $\{0,1\}^{2n}$ for every fixed subkey $k_2$, the trajectory distribution $Q$ satisfies $\Pr_Q(Z = \pm 1) = 1/2$, $\Cpair \mid (Z = +1) \sim \mathcal{O}_1$, and $\Cpair \mid (Z = -1) \sim \mathcal{O}_0$ under any (deterministic or randomized) key schedule. Consequently, $\E_Q[Z \cdot \mathbf{h}(\Cpair)] = \frac{1}{2}\bm{\mu}_{\mathrm{online}}$. Moreover, Bayes' rule under equal priors with $Q(s \mid Z = +1) = P_{E_1}(s)$ and $Q(s \mid Z = -1) = 2^{-2n}$ yields
\[
  g^*(s) \triangleq \E_Q[Z \mid \Smid = s] = \frac{P_{E_1}(s) - 2^{-2n}}{P_{E_1}(s) + 2^{-2n}} \in [-1, 1],
\]
with $\E_Q[g^*(\Smid)] = \E_Q[Z] = 0$.

Substituting $Z = g^*(\Smid) + (Z - g^*(\Smid))$ into $\frac{1}{2}\bm{\mu}_{\mathrm{online}} = \E_Q[Z \cdot \mathbf{h}(\Cpair)]$ gives
\[
  \frac{1}{2}\bm{\mu}_{\mathrm{online}}
  = \E_Q\big[g^*(\Smid)\,\mathbf{h}(\Cpair)\big] + \E_Q\big[(Z - g^*(\Smid))\,\mathbf{h}(\Cpair)\big].
\]
For the second term, conditioning on $\Smid$ and using $\E_Q[Z - g^*(\Smid) \mid \Smid] = 0$ yields
\[
\begin{aligned}
  &\E_Q\big[(Z - g^*(\Smid))\,\mathbf{h}(\Cpair)\big] \\
  &= \E_Q\!\Big[\E_Q\big[(Z - \E_Q[Z \mid \Smid])\,\mathbf{h}(\Cpair) \;\big|\; \Smid\big]\Big] \\
  &= \E_Q\!\big[\Cov_Q(Z, \mathbf{h}(\Cpair) \mid \Smid)\big] \\
  &= \frac{1}{2}\bm{\delta}_{\mathrm{ks}}.
\end{aligned}
\]
For the first term, since $\E_Q[g^*(\Smid)] = 0$, we have $\E_Q[g^*(\Smid)\,\mathbf{h}(\Cpair)] = \E_Q[(\mathbf{h}(\Cpair) - \bm{\mu}_{h,Q})\,g^*(\Smid)]$. By ZCA whitening, $\E_Q[\tilde{\mathbf{g}}_Q] = \mathbf{0}$ and $\E_Q[\tilde{\mathbf{g}}_Q \tilde{\mathbf{g}}_Q^\top] = I_d$, so $1$ and $\tilde{g}_{Q,1}, \dots, \tilde{g}_{Q,d}$ form an orthonormal basis of the affine span $\Span(1, \mathbf{g}_\phi) \subset L^2(Q)$, and by the Tower Property on $\Smid$, $\E_Q[g^*(\Smid)\tilde{\mathbf{g}}_Q(\Smid)] = \E_Q[Z\tilde{\mathbf{g}}_Q(\Smid)] = \mathbf{c}_1^{(Q)}$. Decomposing $g^*(\Smid) = (\mathbf{c}_1^{(Q)})^\top \tilde{\mathbf{g}}_Q(\Smid) + g_\perp^*(\Smid)$ and $\mathbf{h}(\Cpair) - \bm{\mu}_{h,Q} = \mathbf{C}_2^{(Q)}\tilde{\mathbf{g}}_Q(\Smid) + \mathbf{h}_\perp(\Smid, \Cpair)$ gives $\E_Q[g_\perp^*\tilde{\mathbf{g}}_Q] = \mathbf{0}$ and $\E_Q[\mathbf{h}_\perp \tilde{\mathbf{g}}_Q^\top] = \mathbf{0}$, so cross-terms vanish:
\[
  \E_Q\big[g^*(\Smid)\,\mathbf{h}(\Cpair)\big]
  = \mathbf{C}_2^{(Q)}\underbrace{\E_Q[\tilde{\mathbf{g}}_Q \tilde{\mathbf{g}}_Q^\top]}_{I_d}\mathbf{c}_1^{(Q)} + \E_Q[\mathbf{h}_\perp g_\perp^*]
  = \mathbf{C}_2^{(Q)}\mathbf{c}_1^{(Q)} + \mathbf{r}_\perp^{(Q)}.
\]
Conditioning on $\Smid$ yields $\mathbf{r}_\perp^{(Q)} = \E_Q[\bar{\mathbf{h}}_\perp(\Smid)\,g_\perp^*(\Smid)]$ where
\[
  \bar{\mathbf{h}}_\perp(s)
  = (\E_Q[\mathbf{h}(\Cpair)\mid\Smid=s]-\bm{\mu}_{h,Q})
    - \mathbf{C}_2^{(Q)}\tilde{\mathbf{g}}_Q(s),
\]
giving $\|\mathbf{r}_\perp^{(Q)}\|_2 \le \|\bar{\mathbf{h}}_\perp\|_{L^2(Q)}\|g_\perp^*\|_{L^2(Q)}$. Combining both terms and multiplying by $2$ establishes Eq.~\eqref{eq:orth_decomp}.
\qed
\end{proof}

\begin{proof}[of Corollary~\ref{cor:indep_keys}]
\textbf{Part 1 (Independent Round Keys Without Whitening).}
Let $\mu_{K_2}$ denote the common marginal law of $K^{(2)}$ under $Z = \pm 1$, and define the $E_2$ transition kernel for every $s = (x, x') \in \{0,1\}^{2n}$ and $c \in \{0,1\}^{2n}$:
\[
  \mathcal{K}_{E_2}(c \mid s) \triangleq \Pr_{K^{(2)} \sim \mu_{K_2}}\!\Big(\big(E_2(x, K^{(2)}),\, E_2(x', K^{(2)})\big) = c\Big).
\]
Notice that $\mathcal{K}_{E_2}(c \mid s)$ is well-defined for \emph{all} $s \in \{0,1\}^{2n}$, including diagonal or unreachable states where $P_{E_1}(s) = 0$. By construction of $Q$ and independence of $K^{(2)}$ from $(P, K^{(1)})$ under $Z=+1$ and from $(Y, Y')$ under $Z=-1$:
\begin{align*}
  Q(Z = z, \Smid = s, \Cpair = c) &= Q(Z = z, \Smid = s)\,\mathcal{K}_{E_2}(c \mid s) \\
  &\qquad \forall\, (z, s, c) \in \{-1, +1\} \times \{0,1\}^{2n} \times \{0,1\}^{2n}.
\end{align*}
Summing over $z \in \{-1, +1\}$ gives $Q(\Smid = s, \Cpair = c) = Q(\Smid = s)\,\mathcal{K}_{E_2}(c \mid s)$. Because $Q(\Smid = s) = \frac{1}{2}P_{E_1}(s) + 2^{-(2n+1)} > 0$ everywhere on $\{0,1\}^{2n}$, dividing by $Q(\Smid = s)$ yields $Q(\Cpair = c \mid \Smid = s) = \mathcal{K}_{E_2}(c \mid s)$ and $Q(z, c \mid s) = Q(z \mid s)Q(c \mid s)$ for all $(z, s, c)$, proving $Z \indep \Cpair \mid \Smid$ without dividing by zero when $P_{E_1}(s)=0$. Under $Z \indep \Cpair \mid \Smid$, $\Cov_Q(Z, \mathbf{h}(\Cpair) \mid \Smid) = \mathbf{0}$ pointwise, so $\bm{\delta}_{\mathrm{ks}} = \mathbf{0}$ and Theorem~\ref{thm:l2q} reduces directly to Eq.~\eqref{eq:adv_identity}.

\medskip
\noindent\textbf{Part 2 (Independent Full-State Whitening).}
If $E_2(x, K^{(2)}) = \tilde{E}_2(x \oplus K_{\mathrm{mid}}, \tilde{K}^{(2)})$ with $K_{\mathrm{mid}} \sim U(\{0,1\}^n)$ independent of $(Z, \Smid, \tilde{K}^{(2)})$, then conditioned on $(Z=z, \Smid=(x,x'))$, $W = x \oplus K_{\mathrm{mid}} \sim U(\{0,1\}^n)$ and $(W, W') = (W, W \oplus (x \oplus x'))$ has conditional law depending solely on $\DX = x \oplus x'$. Hence $Q(\Cpair = c \mid Z=z, \Smid=s) = \tilde{\mathcal{K}}_{E_2}(c \mid x \oplus x')$, yielding $\Cpair \indep (Z, \Smid) \mid \DX$ and $Z \indep \Cpair \mid \DX$. Applying the Tower Property on $(\DX, \Cpair)$ then gives $\frac{1}{2}\bm{\mu}_{\mathrm{online}} = \E_Q[\E_Q[Z \mid \DX, \Cpair]\,\mathbf{h}(\Cpair)] = \E_Q[g_\Delta^*(\DX)\,\mathbf{h}(\Cpair)]$ with $g_\Delta^*(\delta) = \frac{P_{E_1}^\Delta(\delta) - 2^{-n}}{P_{E_1}^\Delta(\delta) + 2^{-n}}$.
\qed
\end{proof}

\subsection{Proof of \texorpdfstring{Lemma~\ref{lem:rb} (Rao-Blackwell Risk Decomposition)}{Lemma 1}}
\label{app:lem21}

\begin{proof}
Expanding $\mathcal{R}_{\mathrm{E2E}}(h) = \E_Q[((h(\Cpair) - g^*(\Smid)) + (g^*(\Smid) - Z))^2]$ gives
\[
\begin{aligned}
  \mathcal{R}_{\mathrm{E2E}}(h) &= \mathcal{R}_{\mathrm{RB}}(h) + \E_Q\big[(Z - g^*(\Smid))^2\big] \\
  &\quad + 2\,\E_Q\big[(h(\Cpair) - g^*(\Smid))(g^*(\Smid) - Z)\big].
\end{aligned}
\]
Since $Z^2 \equiv 1$ and $\E_Q[Z g^*(\Smid)] = \E_Q[(g^*(\Smid))^2] = \sigma_1^2$, the second term equals $1 - \sigma_1^2$. Moreover, since $Q(s) = \frac{1}{2}(P_{E_1}(s) + 2^{-2n})$, $(P_{E_1}(s) - Q(s))/Q(s) = g^*(s)$, so $\sigma_1^2 = \sum_s g^*(s)^2 Q(s) = \chi^2(P_{E_1} \,\|\, Q_{\Smid})$. For the cross-term, conditioning on $\Smid$ gives $\E_Q[g^*(\Smid)(g^*(\Smid) - Z)] = 0$ unconditionally, while
\[
  2\,\E_Q\big[h(\Cpair)(g^*(\Smid) - Z)\big]
  = -2\,\E_Q\big[\Cov_Q(Z, h(\Cpair) \mid \Smid)\big]
  = -\delta_{\mathrm{ks}}(h),
\]
establishing Eq.~\eqref{eq:rb_risk}. Under the independent round-key assumption of Corollary~\ref{cor:indep_keys}(1) ($Z \indep \Cpair \mid \Smid$), $\delta_{\mathrm{ks}}(h) = 0$ for all $h$, so $\mathcal{R}_{\mathrm{E2E}}(h)$ and $\mathcal{R}_{\mathrm{RB}}(h)$ differ only by the constant $1 - \sigma_1^2$ and share the unique Bayes minimizer $h^*(\Cpair) = \E_Q[Z \mid \Cpair]$. Under independent full-state whitening (Corollary~\ref{cor:indep_keys}(2), $Z \indep \Cpair \mid \DX$), conditioning further on $\DX$ yields $\mathcal{R}_{\mathrm{E2E}}(h) = \E_Q[(h(\Cpair) - g_\Delta^*(\DX))^2] + (1 - \sigma_{1,\Delta}^2)$ with $\sigma_{1,\Delta}^2 = \Var_Q(g_\Delta^*(\DX)) \le \sigma_1^2$.
\qed
\end{proof}

\subsection{Proof of \texorpdfstring{Theorem~\ref{thm:gradsnr} and BCE Equivalence}{Theorem 2}}
\label{app:thm22}

\begin{proof}[of Theorem~\ref{thm:gradsnr}]
\textbf{Part 1.} Under any key schedule, the unique $L^2(Q)$ minimizer of $\mathcal{L}_{\mathrm{RB}}$ is $\mathbf{h}^*(\Cpair) = \E_Q[\tilde{\mathbf{g}}_Q(\Smid) \mid \Cpair]$, which has mean $\mathbf{0}$ and satisfies
\begin{align*}
  \mathbf{C}_2^{(Q)}
  &= \E_Q[\mathbf{h}^*(\Cpair)\,\tilde{\mathbf{g}}_Q(\Smid)^\top]
   = \E_Q\!\left[\mathbf{h}^*(\Cpair)\,\E_Q[\tilde{\mathbf{g}}_Q(\Smid) \mid \Cpair]^\top\right] \\
  &= \E_Q[\mathbf{h}^*(\mathbf{h}^*)^\top] = \Cov_Q(\mathbf{h}^*) \succeq 0.
\end{align*}
Because $1$ and $\tilde{g}_{Q,1}, \dots, \tilde{g}_{Q,d}$ form an orthonormal basis of $\Span(1, \mathbf{g}_\phi)$ and $\E_Q[g^* \cdot 1] = 0$, we have $\Pi_{\Span(1, \mathbf{g}_\phi)}(g^*)(\Smid) = (\mathbf{c}_1^{(Q)})^\top \tilde{\mathbf{g}}_Q(\Smid)$ unconditionally, and linearity of conditional expectation gives
\[
  (\mathbf{c}_1^{(Q)})^\top \mathbf{h}^*(\Cpair) = \E_Q\!\left[\Pi_{\Span(1, \mathbf{g}_\phi)}(g^*)(\Smid) \;\Big|\; \Cpair\right].
\]
Under Corollary~\ref{cor:indep_keys}(1) ($Z \indep \Cpair \mid \Smid$), $h^*(\Cpair) = \E_Q[Z \mid \Cpair] = \E_Q[g^*(\Smid) \mid \Cpair]$, so $h^*(\Cpair) - (\mathbf{c}_1^{(Q)})^\top\mathbf{h}^*(\Cpair) = \E_Q[g_\perp^*(\Smid) \mid \Cpair]$, which vanishes almost surely if and only if $(\mathbf{c}_1^{(Q)})^\top\mathbf{h}^*(\Cpair) = h^*(\Cpair)$.

\medskip
\noindent\textbf{Part 2.} At $\mathbf{w}_0 = \mathbf{0}$, $\mathbf{v}_{\mathrm{E2E}} = -Z\,\Phi(\Cpair)$ and $\mathbf{v}_{\mathrm{RB}} = -\tilde{g}^*(\Smid)\,\Phi(\Cpair)$ with $\tilde{g}^* = g^*/\sigma_1$. Under Corollary~\ref{cor:indep_keys}(1) ($Z \indep \Cpair \mid \Smid$), $\E_Q[\mathbf{v}_{\mathrm{RB}}] = -\frac{1}{\sigma_1}\E_Q[\E_Q[Z\mid \Smid, \Cpair]\Phi(\Cpair)] = \frac{1}{\sigma_1}\E_Q[\mathbf{v}_{\mathrm{E2E}}]$. With $M_\Phi \triangleq \E_Q[\|\Phi\|_2^2] > 0$, $Z^2 \equiv 1$ gives $\Tr(\Cov_Q(\mathbf{v}_{\mathrm{E2E}})) = M_\Phi(1 - \rho_{\mathrm{E2E}}^2)$, while $\Tr(\Cov_Q(\mathbf{v}_{\mathrm{RB}})) = M_\Phi(\kappa - \rho_{\mathrm{E2E}}^2/\sigma_1^2) > 0$. Dividing $\GradSNR(\mathbf{v}_{\mathrm{RB}})$ by $\GradSNR(\mathbf{v}_{\mathrm{E2E}})$ yields Eq.~\eqref{eq:gradsnr_ratio}. If $\|\Phi(c)\|_2^2 \le B_\Phi M_\Phi$, then $\kappa \le B_\Phi\E_Q[(\tilde{g}^*)^2] = B_\Phi$, proving $\Omega(1/\sigma_1)$ amplification.

For $d$ orthonormal channels $\tilde{\mathbf{g}}_Q \in \R^d$, let $\sigma_{1,\mathrm{pen}} = \|\mathbf{c}_1^{(Q)}\|_2 \le \sigma_1$ be the $E_1$ signal norm in the $d_{\mathrm{eff}} \le d$ channels penetrating $E_2$ with $\|\E_Q[\tilde{g}_{Q,j}\Phi]\|_2 \asymp u_0$ (while $g_\perp^*$ vanishes across $E_2$, so $\|\E_Q[\mathbf{v}_{\mathrm{E2E}}]\|_2 \asymp \sigma_{1,\mathrm{pen}}u_0$). On decoupled linear heads $\mathbf{W} \in \R^{d \times p}$ at $\mathbf{0}$, $\|\E_Q[\mathbf{V}_{\mathrm{RB}}]\|_F \asymp \sqrt{d_{\mathrm{eff}}}u_0$ and $\Tr(\Cov_Q(\mathbf{V}_{\mathrm{RB}})) \approx d M_\Phi$, giving $\Theta(\sqrt{d_{\mathrm{eff}}/d}/\sigma_{1,\mathrm{pen}})$ gain (exceeding $1/\sigma_1$ whenever $\sigma_{1,\mathrm{pen}} \ll \sigma_1$). On shared backbone parameters $\theta_{\mathrm{bb}}$ with per-channel Jacobians $\mathbf{j}_j = \nabla_{\theta_{\mathrm{bb}}} h_j$ and $\tilde{\mathbf{v}}_{\mathrm{RB}}^{\mathrm{bb}} = -\sum_{j=1}^d \tilde{g}_{Q,j}\mathbf{j}_j$, channel orthonormality $\E_Q[\tilde{g}_{Q,j}\tilde{g}_{Q,k}] = \delta_{jk}$ cancels cross-channel noise at leading order under $E_2$ diffusion ($\mathrm{StdDev} \asymp \sqrt{d M_J}$), whereas constructively aligned expected backbone gradients $\bm{\mu}_j = \E_Q[\tilde{g}_{Q,j}\mathbf{j}_j]$ sum coherently ($\|\sum_{j=1}^{d_{\mathrm{eff}}} \bm{\mu}_j\|_2 \asymp d_{\mathrm{eff}}\mu_0$), yielding $\Theta((d_{\mathrm{eff}}/\sqrt{d})/\sigma_{1,\mathrm{pen}}) = \Theta(\sqrt{d_{\mathrm{eff}}}/\sigma_{1,\mathrm{pen}})$ when $d_{\mathrm{eff}} \asymp d$.
\qed
\end{proof}

\begin{remark}[Equivalence to Binary Cross-Entropy at Initialization]
\label{rem:bce}
For binary cross-entropy $\ell_{\mathrm{BCE}}(f, Z) = \log(1 + e^{-Zf})$ on raw logits $f_\theta(\Cpair)$, $\frac{\partial}{\partial f}\ell_{\mathrm{BCE}}(f, Z)\big|_{f=0} = -\frac{1}{2}Z$. Hence the Step-0 BCE gradient $-\frac{1}{2}Z\,\Phi(\Cpair) = \frac{1}{2}\mathbf{v}_{\mathrm{E2E}}$ has \emph{identical} $\GradSNR$ to $\mathbf{v}_{\mathrm{E2E}}$, and its Bayes-optimal logit $f_{\mathrm{BCE}}^* = 2\,\mathrm{arctanh}(h^*)$ is a strictly monotonic transformation of the MSE minimizer $h^*$.
\end{remark}

\subsection{Proof of \texorpdfstring{Proposition~\ref{prop:shortcut} and Finite-Batch Floor Remark}{Proposition 2}}
\label{app:prop3}

\begin{proof}
Since $|c_1(g_A)c_2(g_A)| > |c_1(g_B)c_2(g_B)| > 0$ and $|c_2(g_B)| > |c_2(g_A)| > 0$, dividing by the strictly positive quantity $|c_1(g_B)c_2(g_A)|$ yields $|c_1(g_A)|/|c_1(g_B)| > \allowbreak |c_2(g_B)|/|c_2(g_A)| > 1$. Both $\log(|c_1(g_A)|/|c_1(g_B)|)$ and $\log(|c_2(g_B)|/|c_2(g_A)|)$ are strictly positive, so $\beta_{\mathrm{crit}} > 1$, and
\[
  \mathcal{J}_\beta(g_B) - \mathcal{J}_\beta(g_A)
  = \log\!\left(\frac{|c_2(g_B)|}{|c_2(g_A)|}\right)\cdot(\beta - \beta_{\mathrm{crit}}) > 0
  \iff \beta > \beta_{\mathrm{crit}}. \quad\qed
\]
\end{proof}

\begin{remark}[Finite-Batch Sampling Floor for Zero-Advantage Shortcuts]
In the smoothed empirical objective Eq.~\eqref{eq:loss_phi}, even a strictly zero-advantage feature ($c_1(g_B) = 0$) has mini-batch second moment $\E[\hat{c}_1(g_B)^2] = 1/B$, inducing a non-vanishing effective floor $\sqrt{1/B + \varepsilon_1^2}$ ($\approx 7.9 \times 10^{-3}$ at $B=16384, \varepsilon_1=10^{-3}$) that further favors high-$c_2$ unwhitened state features in deep rounds.
\end{remark}

\subsection{Proof of \texorpdfstring{Proposition~\ref{prop:dpi} (Multi-Hop DPI Compression Loss)}{Proposition 3}}
\label{app:prop4}

\begin{proof}
Under independent subkeys across cuts, define the unified 3-stage measure $Q$ for $Z=-1$ by sampling $S_1 \sim U(\{0,1\}^{2n})$ and pushing forward $S_2 = E_2(S_1, K^{(2)})$ and $\Cpair = E_3(S_2, K^{(3)})$. Because $E_2(\cdot, k_2) \times E_2(\cdot, k_2)$ is a bijection, $S_2 \mid (Z=-1) \sim U(\{0,1\}^{2n})$, matching Hop~2's $(Z, S_2)$ marginal identically and forming the Markov chain $Z \to S_1 \to S_2 \to \Cpair$. Since $\mathcal{H}_1 = \Span(1, \mathbf{h}^{(1)}(S_2)) \subset L^2(\sigma(\mathbf{h}^{(1)}(S_2)), Q)$ contains the constant function $1$, $(g_2^* - \Pi_{\mathcal{H}_1}(g_2^*)) \perp 1$, so $\E_Q[\Pi_{\mathcal{H}_1}(g_2^*)] = \E_Q[g_2^*] = 0$. By the Pythagorean theorem in $L^2(Q)$, second moments equal variances and $\Var_Q(\Pi_{\mathcal{H}_1}(g_2^*)) = \Var_Q(g_2^*) - \Delta_{\mathrm{DPI}}$, where $\Delta_{\mathrm{DPI}} \ge 0$ decomposes into nonlinear DPI loss $\E_Q[(g_2^* - \E_Q[Z\mid \mathbf{h}^{(1)}(S_2)])^2]$ plus linear readout truncation $\E_Q[(\E_Q[Z\mid \mathbf{h}^{(1)}(S_2)] - \Pi_{\mathcal{H}_1}(g_2^*))^2]$.
\qed
\end{proof}

\section{Calibration Protocol and Unbiased Grad-SNR Estimator}
\label{app:calibration}

\subsection{Split-Validation Shrinkage Matched Filter}
\label{app:mf_algebra}

In deep rounds, MSE amplitude shrinkage makes the empirical random-class covariance $\Sigma_{h,\mathrm{rand}}$ poorly conditioned, while estimating $\mathbf{w}^*$ and $\widehat{\Adv}_{\mathrm{pred}}$ on the same validation sample induces $O(\sqrt{d/N_{\mathrm{val}}})$ winner's curse bias. On \texttt{Val-Fit} ($N_{\mathrm{fit}} = 2^{19}\text{--}2^{21}$), Pass~1 freezes $(\bm{\mu}_g, W_{\mathrm{zca}})$ in FP64; Pass~2 estimates $\hat{\mathbf{c}}_1^{(Q)}$, $\hat{\mathbf{C}}_2^{(Q)}$, $\bm{\mu}_{h,\mathrm{rand}}$, and $\Sigma_{h,\mathrm{rand}}$. Setting $D_s = \mathrm{diag}(\sqrt{\mathrm{diag}(\Sigma_{h,\mathrm{rand}}) + 10^{-8}})$, $R_{h,\mathrm{rand}} = D_s^{-1}\Sigma_{h,\mathrm{rand}}D_s^{-1}$, and soft channel-gating factors $g_j = z_{2,j}^2/(z_{2,j}^2 + 4)$ with $z_{2,j} = \|(D_s^{-1}\hat{\mathbf{C}}_2^{(Q)})_{j,\cdot}\|_2 / \sqrt{d/N_{\mathrm{fit}}}$ to suppress pure-noise channels, we solve
\begin{equation}
\begin{aligned}
  \mathbf{u}^* &= \big((1-\gamma)R_{h,\mathrm{rand}} + \gamma I_d\big)^{-1}(\tilde{\mathbf{C}}_2^{\mathrm{gated}}\hat{\mathbf{c}}_1^{(Q)}), \\
  \mathbf{w}^* &= \frac{D_s^{-1}\mathbf{u}^*}{\sqrt{(D_s^{-1}\mathbf{u}^*)^\top \Sigma_{h,\mathrm{rand}} (D_s^{-1}\mathbf{u}^*)}},
\end{aligned}
\end{equation}
with shrinkage $\gamma = 0.10$. In deep weak-signal rounds where $\Sigma_{h,\mathrm{real}} \to \Sigma_{h,\mathrm{rand}}$, this Neyman--Pearson $H_0$ filter coincides asymptotically with the Welch-$Z$ optimal Fisher linear discriminant. An independent \texttt{Val-Pred} stream then evaluates $\widehat{\Adv}_{\mathrm{pred}} = 2\,\mathbf{w}^{*\top}\hat{\mathbf{C}}_2^{(Q)}\hat{\mathbf{c}}_1^{(Q)}$ and midpoint classification threshold $\tau^*$ without selection bias.

\subsection{Monotonic Heavy-Tail Post-Calibration}

\begin{figure}[ht]
  \centering
  \includepaperfig{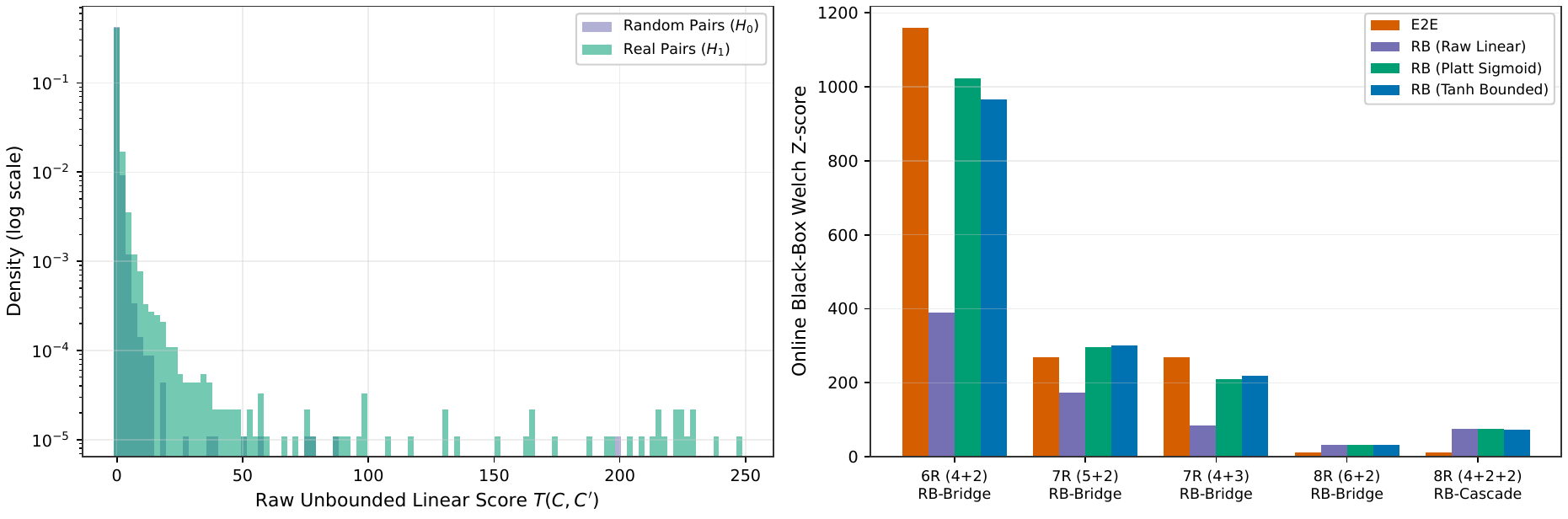}{0.92\textwidth}{GIFT-64 heavy-tail distribution and leak-free monotonic calibration gains across 6R--8R.}
  \caption{Heavy-tail diagnosis on GIFT-64-128: (left) heavy right-tail outliers in 7R (5+2) \textsf{RB-Bridge} raw linear scores; (right) Welch $Z$ recovery across 6R--8R fitted strictly on Val-Pred. Note that all calibration runs in this figure are evaluated at a uniform $N_{\mathrm{test}} = 2^{22}$ pairs (so 6R $Z$-scores are $\approx 2\times$ and 8R $Z$-scores are $\approx 0.5\times$ those in Table~\ref{tab:gift}, which uses $N_{\mathrm{test}} = 2^{20}$ at 6R and $2^{26}$ at 8R).}
  \label{fig:gift_calib}
\end{figure}

In shallow/medium rounds (e.g., 6R--7R GIFT-64 in Table~\ref{tab:gift}), rare high-probability differential trails produce heavy-tailed positive outliers in linear scores $T$, inflating $s_{\mathrm{real}}^2 \gg s_{\mathrm{rand}}^2$ (e.g., real-class skewness $28.17$ and excess kurtosis $1037.6$ on 7R 5+2 \textsf{RB-Bridge}, and excess kurtosis $2770.9$ on 7R 4+3) and depressing Welch $Z$ even when ACC and ROC-AUC match \textsf{E2E}. Fitting a strictly monotonic bounded calibration map---such as Platt sigmoid $\sigma(aT+b)$ or $\tanh(T/s^*)$---exclusively on independent Val-Pred samples preserves ROC-AUC identically ($0.54908 \to 0.54909$) while slashing excess kurtosis to $9.91$ and boosting online Welch $Z$ by \textbf{$2.63\times\text{--}2.83\times$ at 6R} ($389.48 \to 1023.79$, saving $+2.79$ bits) and \textbf{$1.73\times\text{--}2.59\times$ at 7R} ($174.30 \to 301.15$, $10.18$ bits on 5+2; $84.28 \to 218.18$ on 4+3; Figure~\ref{fig:gift_calib}). In deep 8R--9R rounds where multi-round diffusion naturally Gaussianizes $T$ ($\mathrm{ExKurt} \in [-0.1, 3.3]$), Platt calibration acts as an identity map ($1.00\times$ gain). Raw linear scores are always retained when verifying Theorem~\ref{thm:l2q}'s linear prediction gap $|\hat{\varepsilon}_{\mathrm{gap}}/\widehat{\Adv}|$.

\subsection{Unbiased Pairwise U-Statistic Grad-SNR Estimator and Unified Audit}
\label{app:ustat}

For mini-batch gradients of batch size $B$ (where $\GradSNR_B = \sqrt{B}\,\GradSNR_1$), the naive plug-in ratio $\|\bar{\mathbf{v}}\|_2/\hat{\sigma}$ over $M$ batches suffers a positive null-hypothesis floor of $1/\sqrt{M}$. We eliminate this bias via the following pairwise U-statistic:

\begin{lemma}[Unbiased U-Statistic Estimator for Squared Gradient Signal]
\label{lem:ustat}
Let $\mathbf{v}_1, \dots, \mathbf{v}_M \stackrel{\mathrm{i.i.d.}}{\sim} \mathcal{D}$ ($M \ge 2$) have mean $\bm{\mu} = \E[\mathbf{v}_m]$ and trace variance $\sigma^2 = \E[\|\mathbf{v}_m - \bm{\mu}\|_2^2]$. With $\bar{\mathbf{v}} = \frac{1}{M}\sum_{m=1}^M \mathbf{v}_m$ and $\hat{\sigma}^2 = \frac{1}{M-1}\sum_{m=1}^M \|\mathbf{v}_m - \bar{\mathbf{v}}\|_2^2$, the statistic
\begin{equation}
  \widehat{\|\bm{\mu}\|^2}_{\mathrm{U}} \triangleq \|\bar{\mathbf{v}}\|_2^2 - \frac{\hat{\sigma}^2}{M} = \frac{1}{M(M-1)}\sum_{1 \le i \neq j \le M} \langle \mathbf{v}_i, \mathbf{v}_j \rangle
\end{equation}
satisfies $\E[\widehat{\|\bm{\mu}\|^2}_{\mathrm{U}}] = \|\bm{\mu}\|_2^2$ identically, and $\widehat{\GradSNR}_{\mathrm{U}} = \sqrt{\max(0, \widehat{\|\bm{\mu}\|^2}_{\mathrm{U}}/\hat{\sigma}^2)}$ removes the $1/\sqrt{M}$ null floor (declaring a gradient \emph{submerged} whenever $\widehat{\|\bm{\mu}\|^2}_{\mathrm{U}} \le 0$).
\end{lemma}

\begin{proof}
Expanding $\sum_{i \neq j} \langle \mathbf{v}_i, \mathbf{v}_j \rangle = \|\sum_{i=1}^M \mathbf{v}_i\|_2^2 - \sum_{i=1}^M \|\mathbf{v}_i\|_2^2 = M^2\|\bar{\mathbf{v}}\|_2^2 - (\sum_{i=1}^M \|\mathbf{v}_i - \bar{\mathbf{v}}\|_2^2 + M\|\bar{\mathbf{v}}\|_2^2) = M(M-1)\|\bar{\mathbf{v}}\|_2^2 - (M-1)\hat{\sigma}^2$ and dividing by $M(M-1)$ yields $\|\bar{\mathbf{v}}\|_2^2 - \hat{\sigma}^2/M$. Taking expectations on the pairwise form using $\mathbf{v}_i \indep \mathbf{v}_j$ ($i \neq j$) gives $\langle \E[\mathbf{v}_i], \E[\mathbf{v}_j]\rangle = \|\bm{\mu}\|_2^2$.
\qed
\end{proof}

\begin{figure}[ht]
  \centering
  \includepaperfig{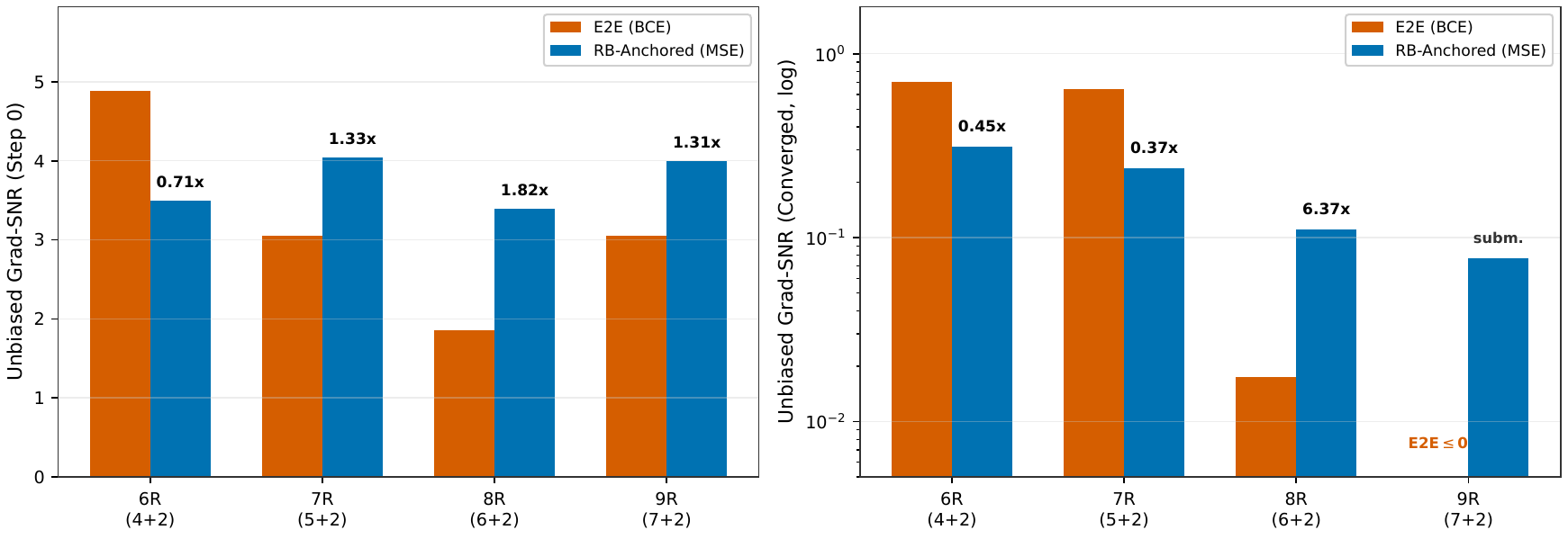}{0.90\textwidth}{Unified-caliber 6R--9R GIFT-64 full-loss unbiased Grad-SNR audit.}
  \caption{Controlled 6R--9R GIFT-64 full-loss unbiased $\GradSNR$ audit ($M=64, B=16384$) comparing \textsf{E2E} (BCE) against \textsf{RB-Anchored} (MSE) on identical backbones: (left) Step~0 at identical random initialization (linear scale); (right) converged steady-state (log scale; 9R \textsf{E2E} is submerged at $\le 0$).}
  \label{fig:gift_unified_grad}
\end{figure}

\paragraph{Unified 6R--9R GIFT-64 Full-Loss Grad-SNR Audit.}
Evaluating full BCE gradients on independently trained E2E networks against full MSE gradients on identical 5-block \texttt{GiftNibbleResNet} backbones with 4-block $E_1$-anchored bridges ($M=64, B=16384$, ZCA covariance error $<0.01$; Figure~\ref{fig:gift_unified_grad}) isolates pure Rao-Blackwell signal-to-noise gain from unwhitened $(b_2,b_3)$ shortcut inflation (which inflated bidirectional 8R inner-product $\GradSNR$ to $30.35$ / $295.03\times$ despite lower online $Z$). Across 6R, 7R, 8R, and 9R, Step-0 $\GradSNR$ ratios progress as $0.71\times, 1.33\times, 1.82\times, 1.31\times$, while converged full-loss $\GradSNR$ transitions from shallow parity ($0.45\times$ at 6R, $0.37\times$ at 7R) to \textbf{$6.37\times$ amplification at 8R} ($0.1109$ vs.\ $0.0174$) and \textbf{complete E2E submergence at 9R} ($\le 0$ vs.\ RB $0.0774$).

\section{Cipher Verification, Hyperparameters, and Extended Diagnostics}
\label{app:ciphers}

\begin{figure}[ht]
  \centering
  \includepaperfig{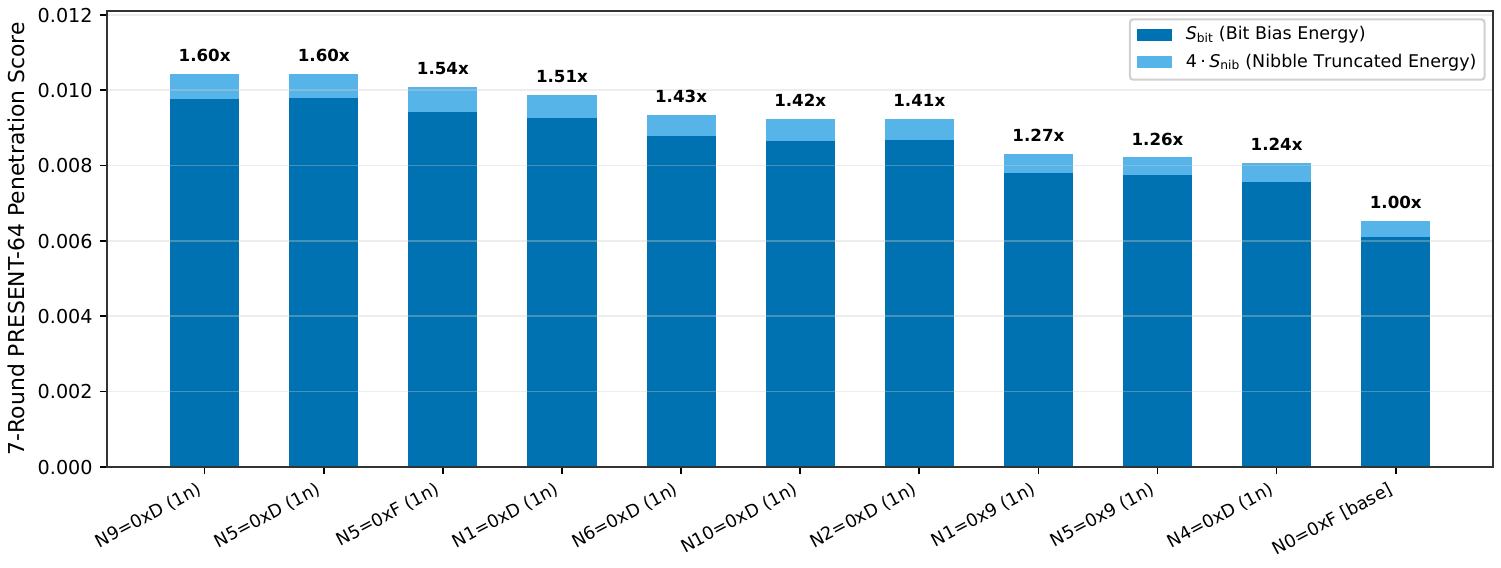}{0.78\textwidth}{Top-10 GPU-discovered input differences vs.\ default \texttt{0x...0F} on 7-round PRESENT-64.}
  \caption{Automated GPU input-difference search on 7-round PRESENT-64, comparing top-10 candidates against default \texttt{0x...0F}.}
  \label{fig:present_diff}
\end{figure}

\paragraph{Implementation Verification and Differential Search.}
Table~\ref{tab:verification} summarizes our bit-exact cipher verification against standard test vectors and 5-round (\texttt{3+2 independent}) empirical checks of Corollary~\ref{cor:indep_keys}. Figure~\ref{fig:present_diff} illustrates the two-stage GPU differential search over all 240 single-nibble and 1,920 structured two-nibble input differences on PRESENT-64 (selecting $\Din^* = \texttt{0x000000D000000000}$, \texttt{N9=0xD}); due to finite-sample ranking variation between two independent runs of the differential search, the top two single-nibble \texttt{0xD} candidates swapped places, so the standalone 7R--10R PRESENT-64 sweep used \texttt{0x0000000000D00000} (\texttt{N5=0xD}) whereas the classical, external SOTA, and plug-in baseline suites used \texttt{0x000000D000000000} (\texttt{N9=0xD}), with each frozen checkpoint's exact input difference recorded in our release manifest. An analogous search on GIFT-64 selects $\Delta_{\mathrm{in,\,GIFT}}^* = \texttt{0x00E0000000000000}$.

\begin{table}[ht]
\centering
\caption{Cipher test-vector verification and 5-round (\texttt{3+2} independent-key) $L^2(Q)$ identity relative error.}
\label{tab:verification}
\resizebox{\textwidth}{!}{%
\begin{tabular}{@{}llcc@{}}
\toprule
Cipher & Architectural Family & Standard / Reference Test-Vector Check & 5R $L^2(Q)$ Identity Error \\
\midrule
\textbf{PRESENT-64}  & Full-Whitening SPN    & Official 31R PRESENT-80 vectors (\texttt{0x00..00}, \texttt{0xFF..FF}) passed & $< 0.50\%$ \\
\textbf{GIFT-64-128} & Partial-Whitening SPN & 100 random 28R bit-exact scalar reference checks passed                      & $0.49\%$   \\
\textbf{SPECK32/64}  & Unwhitened ARX        & Official 22R vector \texttt{(0x6574,0x694c)->(0xa868,0x42f2)} passed         & $0.14\%$   \\
\bottomrule
\end{tabular}%
}
\end{table}

\paragraph{Network and Optimization Hyperparameters.}
For PRESENT-64 and GIFT-64, the SPN backbone (\texttt{NibbleResNet}) encodes keyless-aligned $(C, C', \Delta C)$ into bipolar \texttt{(B, 12, 16)} tensors processed by dual local/global stems and $5$ squeeze-and-excitation residual blocks (hidden width $128$, GELU). For SPECK32/64, the ARX backbone (\texttt{SpeckWordResNet1D}) encodes bipolar \texttt{(B, 6, 16)} lanes with circular $3$-tap convolutions and $16 \times 16$ cross-bit rotation mixing. Bridges use $d=16$ ZCA-whitened channels ($d_1=32 \to d_2=16$ in cascades), batch size $B=16384$ (or $8192$), AdamW ($\mathrm{lr}=10^{-3}$, cosine annealing, gradient clipping $2.0$), $\beta = 1.5$, $\varepsilon_1 = \varepsilon_2 = 10^{-3}$, and $\lambda_{\mathrm{sparse}} = 10^{-4}$.

\paragraph{Extended Diagnostic Runs (Independent Subkeys and SPECK32 9R Table).}
Table~\ref{tab:speck_9r} reports the complete 9-round SPECK32/64 $N_{\mathrm{test}} = 2^{26}$ random-key-per-pair evaluation alongside independent-round-key diagnostic runs: on 10R PRESENT (6+2+2), independent-key \textsf{RB-Indep} achieves $Z = 8.03$ ($R^2 = 0.9466$, projected $N_{\mathrm{req}} = 2^{24.63}$) closely matching real-key \textsf{RB-Cascade} ($Z = 7.04$, projected $N_{\mathrm{req}} = 2^{25.01}$); on 8R GIFT-64 (6+2), \textsf{RB-Indep} achieves $Z = 60.14$ ($R^2 = 0.9999$) closely tracking real-key \textsf{RB-Bridge} ($Z = 64.30$), confirming that cross-round key-schedule correlation has only a minor secondary effect relative to Rao-Blackwell variance reduction.

\begin{table}[ht]
\centering
\caption{SPECK32/64 9-round $N_{\mathrm{test}} = 2^{26}$ evaluation under the random-key-per-pair model (complementing the 7--8 round results in Table~\ref{tab:speck_78r}). None of the tested 9R configurations reaches the preset $Z \ge 5$ threshold at $2^{26}$ pairs.}
\label{tab:speck_9r}
\resizebox{\textwidth}{!}{%
\begin{tabular}{@{}lcccccccc@{}}
\toprule
Method & Split & $N_{\mathrm{test}}$ & Key Mode & $\widehat{\SNR} \pm 95\%\text{ CI}$ & $2^{22}$ $Z$ & $2^{24}$ $Z$ & $2^{26}$ $Z$ & $\log_2(N_{\mathrm{req}})$ \\
\midrule
\textsf{E2E}        & 9R    & $2^{26}$ & speck64 & $1.05 \pm 3.38 \times 10^{-4}$ & $-0.29$ & $-1.51$ & \textbf{0.61} & below thr. \\
\textsf{RB-Cascade} & 6+2+1 & $2^{26}$ & speck64 & $1.44 \pm 3.38 \times 10^{-4}$ & $-0.56$ & $0.90$  & \textbf{0.84} & below thr. \\
\textsf{RB-Bridge}  & 8+1   & $2^{26}$ & speck64 & $0.06 \pm 3.38 \times 10^{-4}$ & $-1.01$ & $-0.89$ & \textbf{0.03} & below thr. \\
\textsf{RB-Indep}   & 8+1   & $2^{26}$ & indep.  & $2.63 \pm 3.38 \times 10^{-4}$ & $0.31$  & $0.20$  & \textbf{1.52} & below thr. \\
\bottomrule
\end{tabular}%
}
\end{table}

\end{document}